\documentclass[11pt,reqno]{amsart}

\usepackage{amssymb}
\usepackage{amscd}
\usepackage{amsfonts}
\usepackage{mathrsfs}
\usepackage{setspace}
\usepackage{version}
\usepackage{mathtools}
\usepackage{enumerate}
\usepackage[english]{babel}
\usepackage{xcolor}
\usepackage[hidelinks,bookmarksnumbered]{hyperref}
\hypersetup{pdftitle={Automatic Continuity and Reference Measures for Law-Invariant Functionals on Cb}}

\newtheorem{theorem}{Theorem}[section]
\newtheorem{lemma}[theorem]{Lemma}

\newtheorem{corollary}[theorem]{Corollary}
\theoremstyle{definition}

\newtheorem{example}[theorem]{Example}

\theoremstyle{remark}
\newtheorem{remark}[theorem]{Remark}
\numberwithin{equation}{section}

\renewcommand{\AA}{\mathcal{A}}
\newcommand{\BB}{\mathcal{B}}

\newcommand{\DD}{\mathcal{D}}

\newcommand{\HH}{\mathscr{H}}

\newcommand{\KK}{\mathcal{K}}
\newcommand{\LL}{\mathcal{L}}
\newcommand{\MM}{\mathscr{M}}

\newcommand{\QQ}{\mathcal{Q}}

\newcommand{\field}[1]{\mathbb{#1}}

\newcommand{\R}{\field{R}}
\newcommand{\N}{\field{N}}
\newcommand{\Z}{\field{Z}}
\newcommand{\Q}{\field{Q}}

\renewcommand{\P}{\field{P}}

\newcommand{\supp}{\mathop{\rm{supp}}}

\renewcommand{\d}{{\rm d}}

\newcommand{\al}{\alpha}
\newcommand{\be}{\beta}
\newcommand{\ga}{\gamma}
\newcommand{\de}{\delta}
\newcommand{\ep}{\varepsilon}

\newcommand{\et}{\eta}

\renewcommand{\th}{\theta}

\newcommand{\la}{\lambda}
\newcommand{\rh}{\rho}
\newcommand{\si}{\sigma}
\newcommand{\ta}{\tau}

\newcommand{\ph}{\varphi}

\newcommand{\ps}{\psi}

\newcommand{\Om}{\Omega}

\renewcommand{\AA}{\mathcal{A}}

\renewcommand{\it}{\textit}
\newcommand{\one}{1}
\newcommand{\Cb}{\text{\rm C}_{\rm b}}

\newcommand{\esssup}[1]{\mathop{#1\text{-}\mathrm{ess\,sup}}\nolimits}
\newcommand{\essinf}[1]{\mathop{#1\text{-}\mathrm{ess\,inf}}\nolimits}

\newcommand{\dist}{\mathop{\text{\upshape{dist}}}\nolimits}

\newcommand{\AVaR}{\text{\rm{AV@R}}}

\newcommand{\ca}{\mathop{\text{\upshape{ca}}}\nolimits}
\renewcommand{\hat}{\widehat}

\title[Law-invariant functionals on $C_b$]{Automatic Continuity and Reference Measures for Law-Invariant Functionals on $C_b$}

\author{Max Nendel}
\address{Department of Statistics and Actuarial Science, University of Waterloo}
\email{mnendel@uwaterloo.ca}

\author{Marcelo  Righi}
\address{School of Administration, Universidade Federal do Rio Grande do Sul}
\email{marcelo.righi@ufrgs.br}

\date{\today}

\thanks{The first-named author gratefully acknowledges financial support through the Natural Sciences and Engineering Research Council of Canada via Discovery Grant no.\ RGPIN-2025-04219}

\begin{document}

\begin{abstract}
We study monotonic $\mu$-law-invariant functionals on $\Cb(\Om)$, where $\mu$ is an atomless Radon probability measure on a completely regular Hausdorff space $\Om$.
We show that, under quasiconvexity, the Fatou property is equivalent to continuity from below and to lower semicontinuity with respect to the supremum norm, the $L^1(\mu)$-seminorm or the mixed topology.\
Convex functionals satisfy all five conditions automatically and admit a dual representation over finite positive Radon measures.\
Even without quasiconvexity, the Fatou property holds if and only if there exists a monotonic $\mu$-law-invariant extension to $L^\infty(\mu)$ that is continuous from below.\
Such an extension is unique and preserves convexity and quasiconvexity.\ In a second step, we prove that a norm lower semicontinuous functional admits a second atomless Radon reference probability precisely when it depends only on the $\mu$-essential infimum and supremum of its argument.\
Under the Fatou property, this criterion reduces to dependence on the essential supremum alone.\
Finally, normalising the supremum of the lower supporting set or the infimum of the upper supporting set recovers the reference measure $\mu$ whenever the corresponding bound exists and is nonzero.\medskip

\par
\smallskip
\noindent\textit{2020 Math.\ Subject Classification.}\ Primary 91G70; Secondary 60B05; 46A20; 28C15.\par
\par
\end{abstract}

\maketitle

\section{Introduction}

Let $\mu$ be an atomless Radon probability measure on a completely regular Hausdorff space $\Om$.\ On the space $\Cb=\Cb(\Om)$ of all bounded continuous functions, we consider a monotonic functional $U\colon\Cb\to\R$ that is $\mu$-law-invariant, i.e., $U(f)=U(g)$ whenever $f$ and $g$ have the same law under $\mu$.\ In this case, $\mu$ is called a reference measure of $U$.\ This paper is devoted to the study of classical questions for law-invariant functionals related to automatic continuity, dual representations, extension to larger spaces, uniqueness of the reference measure among all atomless Radon probabilities, and elicitation of the reference measure on the space $\Cb$.\
The restriction to continuous losses limits the comparisons that law-invariance allows.\ For instance, if $\Om$ is connected and $\mu$ has full support, no continuous loss has a nondegenerate two-point law.\ Moreover, neither rearrangements nor conditional expectations with respect to finite partitions need to preserve continuity.

In the theory of coherent and convex risk measures developed by Artzner et al.~\cite{ArtznerEtAl1999} and F\"ollmer and Schied~\cite{FoellmerSchied2002}, the Fatou property plays a central role in dual representations by countably additive measures, as shown by Delbaen~\cite{Delbaen2002}.\ On $L^\infty(\mu)$, a norm lower semicontinuous, quasiconvex law-invariant functional automatically has the Fatou property.\ This result goes back to Jouini, Schachermayer, and Touzi~\cite{JST2006} and Svindland~\cite{Svindland2010}. We also refer to Liebrich and Munari~\cite{LiebrichMunari} for recent proofs and to Bellini et al.~\cite{BelliniEtAl2021} and Chen et al.~\cite{ChenEtAl2022} for related results on more general spaces.

On $\Cb$, the Fatou property requires lower semicontinuity along uniformly bounded sequences converging $\mu$-almost surely to a continuous limit.\ For monotonic functionals, this implies continuity from below along pointwise increasing sequences with a continuous limit.\ We refer to Cheridito, Kupper, and Tangpi~\cite{CheriditoKupperTangpi2021} for a study of sufficient conditions for dual representations in terms of sequential continuity properties.\ On Polish spaces, Delbaen~\cite{DelbaenCb,DelbaenMonetaryCb} obtained dual representations by countably additive measures for convex increasing functionals that are continuous from below and, in the utility convention, for concave monetary utilities that are continuous from above.\ In the same setting, Nendel~\cite[Theorem~2.2]{Nendel} showed that, for every monotonic functional on $\Cb$, continuity from below is equivalent to lower semicontinuity in the mixed topology of Wiweger~\cite{Wiweger1961}, which, in this setting, coincides with the Mackey topology for the dual pair $(\Cb,\ca)$, where $\ca$ denotes the space of all signed measures of finite variation.

On a general completely regular Hausdorff space, continuity from below need not imply lower semicontinuity in the mixed topology.\ As we show in Remark~\ref{rem:nendel}, if a weakly compact family of finite positive Radon measures fails to be tight, the lower envelope of the corresponding integrals yields a counterexample.

Theorem~\ref{thm:main} recovers the equivalence on every completely regular Hausdorff space when the monotonic functional $U$ is quasiconvex and law-invariant under an atomless Radon probability.\ Neither separability nor metrisability of $\Om$ is required. In this setting, continuity from below is also equivalent to the Fatou property, to norm lower semicontinuity and to lower semicontinuity for the $L^1(\mu)$-seminorm. For convex $U$, all five properties hold automatically, and Corollary~\ref{cor:main} yields a dual representation over finite positive Radon measures.

Our averaging argument is similar in spirit to that of Delbaen~\cite[Lemma~11]{DelbaenNotes} in his Osaka lecture notes.\ Given a uniformly bounded sequence converging in probability, Delbaen replaces each term by an average of equidistributed copies so that the averages converge in $L^\infty$ to the same limit.\ On $\Cb$, the difficulty is to keep the copies continuous. Using monotonicity and quasiconvexity, we first reduce the problem to continuous minorants $g$ with continuous quantiles $q_g$. If $V$ is continuous and uniform on $[0,1]$ under $\mu$, then $q_g(\ta(V+s))$, with $\ta(t)=2\dist(t,\Z)$, is a continuous copy of $g$ for every $s\in\R$. Averaging over a fixed interval of shifts turns $L^1$-convergence of the quantiles into uniform convergence of the averages. Example~\ref{ex:mon.necessary} shows that monotonicity is essential in Theorem~\ref{thm:main}, although it can be dispensed with on $L^\infty(\mu)$.

In a second step, we focus on the extension of law-invariant functionals from $\Cb$ to $L^\infty(\mu)$.\ Starting from $L^\infty(\mu)$, Filipovi\'c and Svindland~\cite{FilipovicSvindland2012}, Koch-Medina and Munari~\cite{KochMedinaMunari2014}, and Gao et al.~\cite{GaoEtAl2018} study extensions of law-invariant risk measures to spaces allowing for unbounded losses.\ Rahsepar and Xanthos~\cite{RahseparXanthos2020} extend dilatation monotone functionals from domains containing all simple random variables, a condition that generally fails for $\Cb$. Denk, Kupper, and Nendel~\cite{DenkKupperNendel2018} extend convex expectations that are continuous from above on a generating Riesz subspace.

Theorem~\ref{thm:extension} shows that $U$ admits a monotonic, $\mu$-law-invariant extension $\hat U$ to $L^\infty(\mu)$ that is continuous from below if and only if $U$ has the Fatou property.\ The extension is unique in this class, and we derive an explicit formula \eqref{eq:quantile-extension} for the extension.\ We construct it by approximating the quantile of a bounded loss from below by continuous quantiles that can be realised on $\Cb$.\ The extension $\hat U$ is convex if and only if $U$ is convex, and the same equivalence holds for quasiconvexity.\ Formula~\eqref{eq:quantile-extension} also shows that the extension preserves cash additivity and positive homogeneity (Remark~\ref{rem:pos.hom}).\ If $U$ is a coherent monetary risk measure, i.e., convex, positively homogeneous and cash additive, applying Kusuoka's representation theorem~\cite{Kusuoka2001} to $\hat U$ yields a representation of $U$ in terms of Average Value-at-Risk,
\[
U(f)=\sup_{m\in\MM}\int_{(0,1]}\AVaR_\al(f)\,m(\d\al),
 \quad\text{where}\quad
 \AVaR_\al(f):=\frac{1}{\al}\int_{1-\al}^1 q_f(u)\,\d u,
\]
for all $f\in\Cb$, where $\MM$ is a nonempty family of probability measures on $(0,1]$ and $q_f$ is the quantile function of $f$ under $\mu$.\ For convex monetary risk measures, the representation of Frittelli and Rosazza Gianin~\cite{FrittelliRosazzaGianin2005} gives the same formula with a penalty $\be(m)$ subtracted from each integral.\ For both representations on general atomless probability spaces, see Delbaen~\cite[Theorem~32]{DelbaenNotes}.

Uniqueness of $\hat U$ for a given $\mu$ leaves open whether $U$ itself determines $\mu$.\ Liebrich~\cite{Liebrich2024} shows that two nonequivalent atomless reference probabilities force a functional on all bounded measurable functions to be constant.\ On $\Cb$, even mutually singular probabilities with the same support yield identical worst-case risks, although the extensions may disagree on indicators.\ Theorem~\ref{thm:extrema} shows that a norm lower semicontinuous $U$ admits a second reference measure precisely when it depends only on the essential infimum and supremum.\ For nonconstant $U$ of this form, the reference measures are exactly the atomless Radon probabilities with support $\supp\mu$.\ With the Fatou property, $U$ then depends only on the essential supremum.\ Among normalised convex monetary risk measures, the sole exception to uniqueness is $U(f)=\sup_{x\in\supp\mu}f(x)$.

Finally, we transfer the method of eliciting reference measures through upper and lower supporting sets by Liebrich and Wang~\cite{LiebrichWang} to $\Cb$.\ More precisely, let $\LL(U)$ and $\HH(U)$ consist of all finite signed Radon measures whose integrals minorise and majorise $U$ on $\Cb$, respectively. The key step is to show that enlarging $\Cb$ to include all bounded measurable copies of its elements with the same law preserves the relevant bounds.\ By Theorem~\ref{thm:monotone-elicitation}, $\sup\LL(U)$ and $\inf\HH(U)$, whenever they exist in the order of signed Radon measures, are nonnegative multiples of $\mu$.\ Normalising either nonzero extremum recovers $\mu$ without any convexity or continuity assumption.

The rest of the paper is organised as follows.\ Section~\ref{sec:automatic-fatou-extension} introduces the setting and proves the automatic continuity results on $\Cb$.\ Section~\ref{sec:extension} characterises when $U$ extends to $L^\infty(\mu)$ and gives an explicit formula for the extension. Section~\ref{sec:uniqueness} determines when the reference measure is unique, and Section~\ref{sec:elicitation} shows how to recover it from the supporting sets of $U$.\ Appendix~\ref{sec:auxiliary} collects auxiliary results on Radon measures and quantiles.\ Appendix~\ref{sec:approximation} develops the approximation results used in the proofs.

\section{Setup and automatic continuity}\label{sec:automatic-fatou-extension}

Let $\Om$ be a completely regular Hausdorff space, endowed with the Borel
$\si$-algebra $\BB:=\BB(\Om)$. Let $\ca$ denote the space of signed Borel measures on $\Om$ with finite variation,
$\ca_+$ its positive cone, and $\ca_+^1$ the subset of Borel probability measures.\ As usual, we denote the variation (measure) of $\nu\in \ca$ by $|\nu|\in \ca_+$.\ Moreover, we denote by $\ca_{r}$ the subset of $\ca$ consisting of all finite variation signed Radon measures on $\Om$, and define $\ca_{+,r}:=\ca_+\cap \ca_r$ and $\ca_{+,r}^1:=\ca_+^1\cap \ca_r$.\ Recall that $\nu\in \ca$ is called a \emph{Radon measure} if, for every $B\in \BB$ and every $\ep>0$, there exists a compact set $C\subseteq B$ with $|\nu|(B\setminus C)<\ep$.\ For a detailed discussion on signed measures of finite variation, we refer to \cite[Chapter 6]{Rudin1987}, and, for Radon measures on topological spaces, to \cite[Chapter 7]{Bogachev2007}.

For $\nu\in \ca_+$ and $B\in \BB$ with $\nu(B)>0$, we write $\nu(\,\cdot\,|B):=\frac{\nu(\,\cdot\,\cap B)}{\nu(B)}$, and recall that $\nu(\,\cdot\,|B)$ is a Radon probability measure if $\nu$ is a Radon measure, see Lemma \ref{lem:abs-cont-radon}. Moreover, $\nu(\,\cdot\,|B)$ is atomless if $\nu$ is atomless.\ As usual, a property is said to hold $\nu$-almost everywhere ($\nu$-a.e.) or, if $\nu$ is a probability measure, $\nu$-almost surely ($\nu$-a.s.) if it holds outside a $\nu$-null set.\ For $\nu\in \ca_+^1$ and Borel measurable maps $f,g\colon \Om\to \R$ we write $f\sim_\nu g$ if $\nu\circ f^{-1}=\nu\circ g^{-1}$.\ A Borel measurable function $V\colon \Om\to [0,1]$ is called \emph{uniform on $[0,1]$ under $\nu$} if its $\nu$-law $\nu\circ V^{-1}$ is the Lebesgue measure on $[0,1]$.\ For $\nu\in\ca$ and a Borel measurable function $f\colon\Omega\to\R$ that is $|\nu|$-essentially bounded, we denote its $\nu$-essential supremum and infimum by
\begin{align*}
\esssup{\nu} f&:=\inf\big\{c\in\R\colon |\nu|(f>c)=0\big\}\quad\text{and}\\
\essinf{\nu} f&:=\sup\big\{c\in\R\colon |\nu|(f<c)=0\big\},
\end{align*}
respectively.

 Throughout, let $\mu\in\ca_{+,r}^1$ be an atomless Radon probability measure.\ As usual, we denote by $\Cb=\Cb(\Om)$ the space of all bounded continuous functions $\Om\to \R$.\ For $f\in \Cb$, let
\[
\|f\|_\infty:=\sup_{x\in\Om}|f(x)|
\]
be the supremum norm of $f$.\ A sequence $(f_k)_{k\in \N}\subset \Cb$ is called \emph{norm-bounded} if $\sup_{k\in \N}\|f_k\|_\infty<\infty$, and the terms \emph{norm lower semicontinuous} and \emph{norm continuous} refer to the supremum norm $\|\cdot\|_\infty$ on $\Cb$.\ For $f,g\in \Cb$, we write $f\leq g$ if $f(x)\leq g(x)$ for all $x\in \Om$. Moreover, we write $f\leq _\mu g$ if $\mu\big(\{x\in \Om\colon f(x)>g(x)\}\big)=0$, and define the $L^1(\mu)$-seminorm on $\Cb$ by
\[
p_\mu(f):=\int_\Om |f|\,\d\mu\quad \text{for }f\in \Cb.
\]
The relation $\leq_\mu$ is defined in the same way for all Borel measurable functions $\Om\to \R$.\ As usual, $L^\infty(\mu)$ denotes the space of all ($\mu$-equivalence classes of) $\mu$-essentially bounded Borel measurable functions $\Om\to \R$.

We denote by $C([0,1])$ the space of all continuous functions $[0,1]\to \R$, and by $L^1([0,1])$ the $L^1$-space w.r.t.\ the Lebesgue measure on (the Borel $\sigma$-algebra on) $[0,1]$.

For a distribution function $F\colon\R\to[0,1]$, define its \emph{generalised inverse} by
\[
 F^{-1}(u):=\inf\big\{x\in\R\colon F(x)\ge u\big\},\qquad 0<u<1.
\]
For every $\mu$-essentially bounded Borel measurable function $f\colon \Om\to \R$, we define the \textit{quantile function} $q_f\colon [0,1]\to \R$ of $f$ (under $\mu$) by
\[
q_f(0):=\essinf{\mu} f,\quad q_f(1):=\esssup{\mu} f,\quad \text{and}\quad q_f(u):=F_f^{-1}(u)\quad \text{for }u\in (0,1).
\] 
Here, $F_f(x):=\mu(f\leq x)$, for $x\in \R$, denotes the (cumulative) distribution function of $f$ (under $\mu$).\ Recall that the support of $\nu\in \ca$ is defined as
\[
 \supp\nu
 :=\big\{x\in\Om\colon |\nu|(O)>0
     \text{ for every open neighbourhood }O\text{ of }x\big\}.
\]
Then, $\supp\nu$ is closed for all $\nu\in \ca$ and, since $\mu$ is a Radon measure, we have $\mu(\Om\setminus\supp\mu)=0$, as well as 
\begin{equation}\label{eq:identity.esssup}
 q_f(1)=\esssup{\mu} f=\sup_{x\in\supp\mu}f(x)\quad \text{for all }f\in \Cb
\end{equation}
and
\begin{equation}\label{eq:identity.essinf}
 q_f(0)=\essinf{\mu} f=\inf_{x\in\supp\mu}f(x)\quad \text{for all }f\in \Cb,
\end{equation}
see Lemma \ref{lem:support}.\

A functional $U\colon \Cb\to\R$ is called \emph{monotonic} if
\[
U(f)\leq U(g) \quad\text{for all }f,g\in \Cb\text{ with }f\leq g.
\]
We say that $U$ is \emph{quasiconvex} if
\[
U\big(\th f+(1-\th)g\big)
\le \max\{ U(f),U(g)\}
\quad\text{for all }f,g\in\Cb\text{ and } \th\in[0,1],
\]
and \emph{$\mu$-law-invariant} if
\[
U(f)=U(g)\quad \text{for all }f,g\in \Cb\text{ with }f\sim_\mu g\text{, i.e., }\mu\circ f^{-1}=\mu\circ g^{-1}.
\]
Observe that, for $f_1,f_2\in \Cb$ with $f_1\leq_\mu f_2$, we have that $f_1\sim_\mu (f_1\wedge f_2)$, so that
\[
 U(f_1)=U(f_1\wedge f_2)\leq U(f_2)
\]
for any monotonic and $\mu$-law-invariant functional $U\colon \Cb\to \R$.

For a sequence $(f_k)_{k\in \N}\subset \Cb$ and $f\colon \Om\to \R$, we write $f_k\nearrow f$ as $k\to \infty$ if $f_k\leq f_{k+1}$ for all $k\in \N$ and $f(x)=\lim_{k\to \infty} f_k(x)$ for all $x\in \Om$.\ We say that a functional $U\colon \Cb\to \R$ is \it{continuous from below} if $U(f)=\lim_{k\to \infty}U(f_k)$ for all sequences $(f_k)_{k\in \N}\subset \Cb$ and $f\in \Cb$ with $f_k\nearrow f$ as $k\to \infty$.

The \emph{mixed topology} is the finest locally convex topology on $\Cb$ that agrees on each norm-bounded set with the topology of uniform convergence on compact subsets of $\Om$.\ A sequence $(f_k)_{k\in \N}\subset \Cb$ converges to $f\in \Cb$ in the mixed topology as $k\to \infty$ if and only if
\begin{equation}\label{eq:conv.mixed}
 \sup_{k\in \N}\|f_k\|_\infty<\infty\quad\text{and}\quad\lim_{k\to \infty}\sup_{x\in K}|f(x)-f_k(x)|=0\quad \text{for every compact }K\subseteq \Om,
\end{equation}
see, for instance, \cite[Theorem 2.3.1]{Wiweger1961} or \cite[Proposition B.2]{GoldysNendelRoeckner2024}.\ For a detailed discussion on the mixed topology and its properties, we refer to \cite{Wiweger1961} and \cite[Appendix B]{GoldysNendelRoeckner2024}.\ The mixed topology belongs to the class of strict topologies, which were introduced in \cite{Buck1958} for locally compact spaces.\ For a survey on strict topologies on $\Cb$ over completely regular Hausdorff spaces, we refer to \cite{FremlinGarlingHaydon1972,Sentilles1972,Wheeler1983}.

We say that a functional $U\colon\Cb\to\R$ has the \emph{Fatou property} if
\begin{equation}\label{eq:cb-fatou}
 U(f)\le\liminf_{k\to\infty}U(f_k)
\end{equation}
for every norm-bounded sequence $(f_k)_{k\in\N}\subset\Cb$ converging $\mu$-almost surely (a.s.) to $f\in\Cb$ as $k\to \infty$.\
Equivalently, one may replace $\mu$-a.s.\ convergence of the sequence $(f_k)_{k\in \N}$ by convergence in $\mu$-probability, see \cite[Equation (1)]{JST2006}.\ Indeed, let $(f_k)_{k\in \N}\subset \Cb$ be norm-bounded with $f_k\to f\in \Cb$ in $\mu$-probability as $k\to \infty$.\ Choose a subsequence $(f_{k_n})_{n\in \N}$ of $(f_k)_{k\in \N}$ with
\[
 \lim_{n\to \infty}U\big(f_{k_n}\big)=\liminf_{k\to \infty} U(f_k).
\]
Then, there exists a further subsequence that converges $\mu$-almost everywhere to $f$, so that the Fatou property yields \eqref{eq:cb-fatou} for the original sequence.\ The converse follows
since $\mu$-a.s.\ convergence implies convergence in $\mu$-probability.

The following theorem establishes the well-known automatic continuity for monotonic, quasiconvex, and law-invariant functionals on $\Cb$.

\begin{theorem}\label{thm:main}
	Let $U\colon \Cb\to\R$ be monotonic, quasiconvex, and
	$\mu$-law-invariant.\ Then, the following are equivalent:
	\begin{enumerate}
		\item[(i)] $U$ is norm lower semicontinuous,
        \item[(ii)] $U$ is lower semicontinuous for the $L^1(\mu)$-seminorm on $\Cb$,
        \item[(iii)] $U$ is lower semicontinuous in the mixed topology,
        \item[(iv)] $U$ has the Fatou property,
        \item[(v)] $U$ is continuous from below.
	\end{enumerate}	
\end{theorem}	

In the convex case, norm continuity follows from monotonicity, which leads to the following corollary.

\begin{corollary}\label{cor:main}
Every monotonic, convex, and $\mu$-law-invariant functional $U\colon\Cb\to\R$ is continuous from
below.\ Moreover, there exists a penalty $\al\colon\ca_{+, r}\to\R\cup\{+\infty\}$ with
\[
 U(f)=\sup_{\nu\in\ca_{+,r}}\bigg(\int_\Om f\,\d\nu-\al(\nu)\bigg)
 \quad \text{for all }f\in\Cb.
\]
\end{corollary}

We prepare the proof of Theorem \ref{thm:main} with the following key lemma.

\begin{lemma}\label{lem:norm-to-lone}
Let $U\colon\Cb\to\R$ be monotonic, quasiconvex, $\mu$-law-invariant, and norm lower semicontinuous.\ Then, for all $f\in \Cb$,
\begin{equation}\label{eq:norm-to-lone}
U(f)=\sup_{g\in \HH_f} U(g)\quad \text{with}\quad \HH_f:=\big\{ g\in \Cb\colon q_g\in C([0,1])\text{ and }g\leq f\big\}.
\end{equation}
Moreover, $U$ is lower semicontinuous for the $L^1(\mu)$-seminorm.
\end{lemma}

\begin{proof}
Let $f\in \Cb$.\ We first prove \eqref{eq:norm-to-lone}.\ By \eqref{eq:interval-minorants.1}, the set $\HH_f$ is nonempty and, by monotonicity of $U$, the right-hand side in \eqref{eq:norm-to-lone} is less than or equal to the left-hand side in \eqref{eq:norm-to-lone}. In order to prove the converse inequality, let $\ep>0$.\ Then, by Lemma \ref{lem:interval-minorants}, there exist $n\in \N$ and $g_1,\ldots, g_n\in \HH_f$ with
\[
f-\ep\leq_\mu \frac1n\sum_{i=1}^n g_i.
\]
By $\mu$-law-invariance, monotonicity, and quasiconvexity of $U$, we thus get
\[
U(f-\ep)\leq U\bigg(\frac1n\sum_{i=1}^n g_i\bigg)\leq \max_{i=1,\ldots, n} U(g_i)\leq \sup_{g\in \HH_f} U(g).
\]
Using the norm lower semicontinuity of $U$, we thus find that
\[
 U(f)\leq \liminf_{\ep\downarrow 0} U(f-\ep)\leq \sup_{g\in \HH_f} U(g).
\]
It remains to prove lower semicontinuity of $U$ w.r.t.\ the $L^1(\mu)$-seminorm $p_\mu$.\ To that end, let $(f_k)_{k\in \N}\subset \Cb$ with $p_\mu(f-f_k)\to 0$ as $k\to \infty$, $V\colon \Om\to [0,1]$ be continuous and uniform on $[0,1]$ under $\mu$, see Lemma \ref{lem:uniform}, and $g\in \HH_f$.\ Since $g\leq f$, it follows that
\[
 p_\mu(g-g\wedge f_k)\leq p_\mu(f-f_k)\to 0 \quad \text{as }k\to \infty.
\]
By Lemma \ref{lem:interval-minorants}, for all $k\in \N$, there exists $g_k\in \HH_{g\wedge f_k}$ with $p_\mu(g\wedge f_k-g_k)\leq \frac1k$.\ Using the triangle inequality, this implies that $p_\mu(g-g_k)\to 0$ as $k\to \infty$.\

Now, let $\de\in (0,1)$ and $A_\de$ be given by \eqref{eq.def.Adelta}.\ Using \eqref{eq:periodic-quantile-average.2} together with the Fr\'echet--Hoeffding bound \eqref{eq:quantile-contraction}, 
it follows that
\[
\|A_\de g-A_\de g_k\|_\infty\leq \frac1\de p_\mu(g-g_k)\to 0\quad \text{as }k\to\infty.
\]
Hence, by norm lower semicontinuity and monotonicity of $U$ together with \eqref{eq:periodic-quantile-average},
\[
U(A_\de g)\leq \liminf_{k\to \infty} U(A_\de g_k)\leq  \liminf_{k\to \infty} U(g_k) \leq\liminf_{k\to \infty}U(g\wedge f_k)\leq \liminf_{k\to \infty}U(f_k).
\]
Using again \eqref{eq:periodic-quantile-average} together with monotonicity of $U$, this implies that
\[
U(g)\leq \liminf_{k\to \infty}U(f_k).
\]
Now, $U(f)\leq \liminf_{k\to \infty}U(f_k)$ follows from \eqref{eq:norm-to-lone}.
\end{proof}

\begin{proof}[Proof of Theorem~\ref{thm:main}]
Lemma~\ref{lem:norm-to-lone} gives (i) $\Rightarrow$ (ii).\ To see that (ii) implies (iii), observe that, for $R>0$ and any nonempty compact $K\subset\Om$, we have
\[
 p_\mu(f)\le\sup_{x\in K}|f(x)|+R\,\mu(\Om\setminus K)
\]
for all $f\in \Cb$ with $\|f\|_\infty\leq R$.\ Since $\mu$ is a Radon measure, hence tight, this estimate implies that $p_\mu$ is a continuous seminorm for the mixed topology.\ As a consequence, lower semicontinuity w.r.t.\ the seminorm $p_\mu$ implies lower semicontinuity in the mixed topology.

The fact that (iii) implies (i) follows from the well-known fact that the mixed topology is coarser than the $\|\cdot\|_\infty$-topology, so that we have proved the equivalence between the statements (i)--(iii).\ Using dominated convergence, (ii) implies (iv) and, by definition, (iv) implies (v).\ It remains to prove the implication (v) $\Rightarrow$ (i). To that end, let $(f_k)_{k\in \N}\subset \Cb$ and $f\in \Cb$ with $\|f_k-f\|_\infty\to0$ as $k\to \infty$. Fix $m\in \N$.\ Then, there exists $k_0\in \N$ such that
\[
f-\frac1m\le f_k\quad \text{for all }k\in \N\text{ with }k\geq k_0.
\]
By monotonicity of $U$,
\[
U\big(f-\tfrac1m\big)\leq \liminf_{k\to\infty}U(f_k).
\]
Since $f-\frac1m\nearrow f$ as $m\to \infty$, continuity from below gives
\[
U(f)
=\lim_{m\to\infty}U\big(f-\tfrac1m\big)\le
\liminf_{k\to\infty}U(f_k).
\]
The proof is complete.
\end{proof}

\begin{proof}[Proof of Corollary~\ref{cor:main}]
For all $f\in \Cb$, the real function $\R\to \R,\, t\mapsto U(f+t)-U(f)$ is convex, hence continuous, which, together with monotonicity of $U$, implies norm continuity of $U$.\ By Theorem \ref{thm:main}, this implies lower semicontinuity in the mixed topology.\ On the other hand, every linear functional $\ell\colon \Cb\to \R$ with
\[
\sup_{f\in \Cb}\big(\ell (f)-U(f)\big)<\infty
\]
satisfies $\ell (f)\geq 0$ for all $f\in \Cb$ with $f\geq 0$.\ Since $U$ is lower semicontinuous in the mixed topology, by standard duality theory in locally convex spaces, the claim follows from the fact that any positive element in the topological dual of $\Cb$ with the mixed topology corresponds to an element in $\ca_{+,r}$.\ This is, for example, a direct consequence of the definition of the mixed topology and \cite[Theorem 7.10.6]{Bogachev2007}.
\end{proof}

\begin{remark}\label{rem:nendel}
In \cite[Theorem~2.2]{Nendel}, it is proved that, for a Polish space $\Om$ and every monotonic functional $U\colon \Cb\to \R$, continuity from below is equivalent to lower semicontinuity in the mixed topology.\ Theorem \ref{thm:main} extends this equivalence for law-invariant and quasiconvex functionals beyond the Polish setting.\ One is tempted to ask whether \cite[Theorem~2.2]{Nendel} potentially extends beyond the Polish setting.\ We discuss this question in the sequel.

Clearly, \cite[Theorem~2.2]{Nendel} holds if $\Om$ is a  compact Hausdorff space.\ In this case, the mixed topology coincides with the topology induced by the supremum norm $\|\cdot\|_\infty$, so that a functional $U\colon \Cb\to \R$ is lower semicontinuous in the mixed topology if and only if it is norm lower semicontinuous.\ By Dini's lemma, $f_k\nearrow f$ as $k\to \infty$ implies $\|f-f_k\|_\infty\to 0$ as $k\to \infty$ for all sequences $(f_k)_{k\in \N}\subset \Cb$ and $f\in \Cb$, so that every monotonic and norm lower semicontinuous functional $U\colon \Cb\to \R$ is continuous from below.\ Conversely, every monotonic functional $U\colon \Cb\to \R$ that is continuous from below is norm lower semicontinuous, see the proof of the implication (v) $\Rightarrow$ (i) in Theorem \ref{thm:main}, which only uses monotonicity.

However, \cite[Theorem~2.2]{Nendel} fails as soon as $\Om$ is not a Prohorov space, i.e., $\Om$ is a completely regular Hausdorff space in which there exists a weakly compact set $C\subseteq \ca_{+,r}$ that is not tight, see \cite[Definition 8.10.8]{Bogachev2007}. In this case, one chooses a set $C\subseteq \ca_{+,r}$ that is weakly compact but not tight, and defines
\[
U(f):=\min_{\nu\in C} \int_\Om f\, \d \nu\quad \text{for all }f\in \Cb.
\]
Then, one readily verifies that $U$ is monotonic and concave.\ Moreover, $U$ is continuous from below.\ Indeed, let $(f_k)_{k\in \N}\subset \Cb$ and $f\in \Cb$ with $f_k\nearrow f$ as $k\to \infty$.\ Then, by monotone convergence, for each $\nu\in C$
\[
 \int_\Om f_k\, \d \nu\nearrow \int_\Om f\, \d \nu\quad \text{as }k\to \infty.
\]
Since $C$ is weakly compact, Dini's lemma thus implies that
\[
 0\leq U(f)-U(f_k)\leq \sup_{\nu\in C} \bigg(\int_\Om f\, \d \nu-\int_\Om f_k\, \d \nu\bigg)\to 0\quad \text{as }k\to \infty.
\]
Let $\KK$ denote the set of all compact subsets $K\subseteq \Om$.\ Since $C$ is not tight, there exists $\ep>0$ such that, for each $K\in \KK$, there exists $\nu_K\in C$ with $\nu_K(\Om\setminus K)>\ep$. Since $\nu_K\in \ca_{+,r}$, for each $K\in \KK$, there exists $L_K\in \KK$ with $L_K\subseteq \Om\setminus K$ such that $\nu_K(L_K)\geq \ep$. Since $\Om$ is completely regular, for each $K\in \KK$, there exists $f_K\in \Cb$ with $-1\leq f_K\leq 0$, $f_K|_{K}=0$, and $f_K|_{L_K}=-1$.\ Then,
\[
U(f_K)\leq \int_\Om f_K\, \d \nu_K\leq-\nu_K(L_K)\leq-\ep\quad \text{for all }K\in \KK.
\]
Ordering the set $\KK$ by inclusion, the net $(f_K)_{K\in \KK}$ is norm-bounded and eventually zero on each compact, so that $(f_K)_{K\in \KK}$ converges to zero in the mixed topology.\ Since $U(0)=0$, it follows that $U$ is not lower semicontinuous in the mixed topology.\ An explicit example for a completely regular Hausdorff space that is not a Prohorov space is given by the set of rational numbers $\Q$, endowed with the trace topology of the usual topology on $\R$, cf.\ \cite[Theorem 8.10.17]{Bogachev2007}.\ Observe that every set of probability measures on a compact Hausdorff space is tight, so that every compact Hausdorff space is a Prohorov space.

If $\Om$ is a Radon space, i.e., a completely regular Hausdorff space where every finite Borel measure is a Radon measure, the situation is more complicated.\ Observe that $\Q$ is a Radon space but not a Prohorov space, so that \cite[Theorem 2.2]{Nendel} does not hold on every Radon space.\ An example for a completely regular Hausdorff space that is not a Radon space is $\Om=[0,1)$, endowed with the Sorgenfrey topology, i.e., the topology generated by the intervals $[s,t)$, $0\le s<t\le1$.\ Its Borel sets agree with the usual Borel sets of $[0,1)$, but every compact subset of $\Om$ is countable, see \cite[Example~7.2.4]{Bogachev2007}.\ Considering
\[
U(f):=\int_\Om f\, \d \la\quad\text{for all }f\in \Cb,
\]
where $\la$ is the Lebesgue measure on $\BB$, yields a functional that is continuous from below but not lower semicontinuous in the mixed topology.\ Indeed, since the Sorgenfrey interval is perfectly normal, see \cite[Example 6.1.19]{Bogachev2007}, the Baire and Borel $\sigma$-algebras on $\Om$ coincide, so that, by \cite[Theorem 7.10.1]{Bogachev2007}, $\la$ is the only Borel measure that represents $U$.\ Hence, by \cite[Theorem 7.10.6]{Bogachev2007} and the definition of the mixed topology, the linear functional $U$ is not continuous and therefore not lower semicontinuous in the mixed topology.\ On the other hand, by \cite[Example 7.1.3]{Bogachev2007}, there exists a compact Hausdorff space, which is not a Radon space, so that \cite[Theorem 2.2]{Nendel} can also hold if $\Om$ is not a Radon space.
\end{remark}

\begin{example}
We point out that norm lower semicontinuity is essential for $\mu$-law-invariant monotonic quasiconvex functionals to be continuous from below. To see this, consider
$$U(f):=\one_{[0,\infty)}\bigg(\int_\Om f\,\d\mu\bigg)\quad \text{for all }f\in \Cb.$$ 
Then, $U$ is monotonic, law-invariant and quasiconvex.\ However, $U\big(-\frac1k\big)=0$ for all $k\in \N$ and $U(0)=1$.\ 
\end{example}

In a similar fashion also the assumption that the reference measure $\mu$ is atomless cannot be dropped as the following example shows.

\begin{example}\label{ex:nonatomic}
Let $\Om=\N$ with the discrete topology and let $\mu(\{n\})=2\cdot 3^{-n}$ for $n\in \N$.\ Define
\[
U(f):=\limsup_{n\to \infty}f(n)\quad \text{for all }f\in \Cb.
\]
Then, $U$ is monotonic, convex, $\mu$-law-invariant, and norm lower semicontinuous. However, $U(\one_{\{1,\ldots,k\}})=0$ for all $k\in \N$, whereas $U(1)=1$, which shows that $U$ is not continuous from below.
\end{example}

In contrast to \cite[Theorem 1]{LiebrichMunari}, monotonicity is a necessary requirement for $U$ in order to obtain the equivalences in Theorem \ref{thm:main} as the following example shows.

\begin{example}\label{ex:mon.necessary}
Let $\Om=\N\times(0,1)$, where $\N$
is again endowed with the discrete topology and $(0,1)$ is endowed with the standard topology, and let $\la$ denote Lebesgue measure on
$(0,1)$.\ We then consider the atomless Radon probability measure $\mu$ with full support, defined by the product measure
\[
 \mu(\{n\}\times B)=2\cdot 3^{-n}\la(B)\quad \text{for }n\in \N\text{ and } B\in\BB\big((0,1)\big),
\]
where $\BB\big((0,1)\big)$ denotes the Borel $\si$-algebra on $(0,1)$. Let $c_0$ denote the space of all sequences $(a_n)_{n\in \N}\subset \R$ with $\lim_{n\to \infty}a_n=0$.\ We then consider the linear subspace
\[
 \AA=\big\{f\in\Cb\colon \text{there exists } (a_n)_{n\in \N}\in c_0\text{ s.t.\ }f(n,x)=a_n \text{ for all }(n,x)\in\Om\big\}.
\]
Since the map $(a_n)_{n\in \N}\mapsto [(n,x)\mapsto a_n]$ is an isometric isomorphism
between $c_0$ and $\AA$ and $c_0$ is complete, it follows that $\AA$ is norm-closed.

 Let $f\in\AA$ with
$f(n,x)=:a_n$ for all $(n,x)\in \Om$, and suppose that $g\in\Cb$ has the same law as $f$ under $\mu$.
Since $a_n\to0$ as $n\to \infty$, the set $S=\{a_n\colon n\in \N\}\cup\{0\}$ is closed
and countable. The open set $g^{-1}(\R\setminus S)$ has measure zero since $\mu\circ f^{-1}=\mu\circ g^{-1}$.\ Since $\mu$ has full support, this set is empty. For each $n\in \N$, the image $g\big(\{n\}\times(0,1)\big)$ is therefore a connected
subset of $S$ as $g$ is continuous, which implies that $g\big(\{n\}\times(0,1)\big)$ is a singleton. We thus have $g(n,x)=:b_n$ for $(n,x)\in \Om$.

For $I\subseteq\N$, let $\eta(I):=\sum_{k\in I}2\cdot 3^{-k}$ be the projection of $\mu$ to the first coordinate.\ By definition of $\eta$, for all $I_1,I_2\in 2^\N$ with $\eta (I_1)=\eta(I_2)$, it follows that $I_1=I_2$.\ For every $s\in S$, the equality $\mu\circ f^{-1}=\mu\circ g^{-1}$ yields
\[
 \eta\big(\{n\in \N\colon a_n=s\}\big)=\mu(f=s)=\mu(g=s)
                      =\eta\big(\{n\in \N\colon b_n=s\}\big),
\]
which shows that $a_n=b_n$
for all $n\in \N$, and therefore $f=g$.\ 

Therefore, $U:=\one_{\Cb\setminus\AA}$ is $\mu$-law-invariant.\ Its sublevel sets are $\emptyset$, $\AA$, and
$\Cb$, all of which are convex and norm-closed. Hence, $U$ is
quasiconvex and norm lower semicontinuous. However, it fails monotonicity
since $U(-1)=1>0=U(0)$.

Finally, let $f_k(n,x)=\one_{\{1,\ldots,k\}}(n)$. Then, $f_k\in \AA$ for all $k\in \N$ with
$0\le f_k\nearrow1$ as $k\to \infty$.\ However, the constant
function $1$ does not belong to $\AA$.\ Hence,
\[
 U(1)=1>0=\liminf_{k\to\infty}U(f_k),
\]
and therefore $U$ fails continuity from below and therefore also the Fatou property as well as lower semicontinuity in the mixed topology.
\end{example}

Last but not least, we show that also quasiconvexity is essential in Theorem \ref{thm:main}.
\begin{example}\label{ex:structural-hypotheses}
Consider the case $\Om=(0,1)$ with the standard topology and 
$$U(f):=\inf_{x\in(0,1)}f(x)\quad \text{for all }f\in \Cb.$$
Then, $U$ is monotonic and norm lower semicontinuous.\ Let $\la$ be the Lebesgue measure on $(0,1)$.\ Since $\la$ has full support, the infimum of a bounded continuous function equals its essential infimum, so that $U$ is $\la$-law-invariant.\ However, $f_k(x):=\min\{kx,1\}\nearrow1$ as $k\to \infty$ for all $x\in (0,1)$ with $U(f_k)=0$ for every $k\in \N$, while $U(1)=1$.
\end{example}

\section{Extension to bounded measurable functions}\label{sec:extension}

Throughout this section, we regard every $f\in\Cb$ as an element of $L^\infty(\mu)$ by passing to its $\mu$-equivalence
class.\ We say that a functional $U\colon L^\infty(\mu)\to \R$ is \textit{monotonic} if
\[
U(f)\leq U(g)\quad \text{for all }f,g\in L^\infty(\mu)\text{ with }f\leq_\mu g.
\]
Moreover, we say that a functional $U\colon L^\infty(\mu)\to \R$ is \emph{continuous from below} if $U(f)=\lim_{k\to \infty}U(f_k)$ for all sequences $(f_k)_{k\in \N}\subset L^\infty(\mu)$ and $f\in L^\infty(\mu)$ with $f_k\leq_\mu f_{k+1}$ for all $k\in \N$ and $f_k\to f$ $\mu$-a.s.\ as $k\to \infty$.\ The notions of $\mu$-law-invariance, quasiconvexity, convexity, the Fatou property, and the quantile function $q_f$ are defined for functionals on and elements of $L^\infty(\mu)$ in the same way as for $\Cb$, see also \cite[Section 4.4 and Section 4.6]{zbMATH08144690} and \cite{LiebrichMunari}.

\begin{remark}\label{rem.cont.below.fatou}
Observe that a monotonic functional $U\colon L^\infty(\mu)\to \R$ is continuous from below if and only if it has the Fatou property, see, for instance, \cite[Theorem 4.33]{zbMATH08144690}.\ Indeed, for the nontrivial implication, let $(f_k)_{k\in \N}\subset L^\infty(\mu)$ be norm-bounded with $f_k\to f\in L^\infty(\mu)$ $\mu$-a.s.\ as $k\to \infty$. Defining $g_k:=\inf_{n\geq k}f_n\in L^\infty(\mu)$ for $k\in \N$, it follows that $g_k\leq_\mu g_{k+1}$ for all $k\in \N$ and $g_k\to f$ $\mu$-a.s.\ as $k\to \infty$.\ Using the continuity from below and monotonicity of $U$, we find that
\[
U(f)=\lim_{k\to \infty} U(g_k)\leq \lim_{k\to \infty}\inf_{n\geq k} U(f_n)=\liminf_{k\to \infty} U(f_k).
\]
\end{remark}

We point out that not every law of a bounded measurable function can be realised by an element of $\Cb$.\ Indeed, choosing $\Om:=[0,1]$ and $\mu$ as the Lebesgue measure, the law $\frac{\de_{0}+\de_{1}}2$ cannot be realised by a continuous function since, by the intermediate value theorem, every continuous function $f\colon \Om\to \R$ that takes the values $0$ and $1$ satisfies $$\mu\big(f\in (0,1)\big)>0.$$
However, we have the following extension theorem from $\Cb$ to $L^\infty(\mu)$.

\begin{theorem}\label{thm:extension}
Let	$U\colon\Cb\to\R$ be monotonic and $\mu$-law-invariant.\ Then, the following are equivalent:
	\begin{enumerate}
		\item[(i)] $U$ has the Fatou property,
		\item[(ii)] $U$ admits a monotonic and $\mu$-law-invariant extension to $L^\infty(\mu)$ that is continuous from below.
	\end{enumerate}
	In this case, the extension in (ii) is unique and given by
    \begin{equation}\label{eq:quantile-extension}
     \hat U(f):=\sup_{g\in\QQ_f}U(g)\quad\text{with}\quad \QQ_f:=\big\{g\in \Cb\colon q_g\in C([0,1])\text{ and }q_g\leq q_f \big\}
    \end{equation}
	for all $f\in L^\infty(\mu)$.\ The extension $\hat U$ is lower semicontinuous for the $L^1(\mu)$-norm
	on $L^\infty(\mu)$ if and only if $U$ is lower semicontinuous for
	the $L^1(\mu)$-seminorm on $\Cb$.\ Moreover, $\hat U$ is quasiconvex or convex if and only if $U$ is quasiconvex or convex, respectively.
\end{theorem}

\begin{proof}
	The implication (ii)$\,\Rightarrow\,$(i) follows directly from the well-known fact that continuity from below on $L^\infty(\mu)$ implies the Fatou property for every monotonic functional defined on $L^\infty(\mu)$. 

For the other implication, assume that (i) holds.\ Observe that $$\essinf{\mu} f\in \QQ_f\quad \text{and}\quad g\leq_\mu \esssup{\mu} f\quad\text{for all }f\in L^\infty(\mu)\text{ and }g\in \QQ_f,$$
so that, by monotonicity and $\mu$-law-invariance of $U$,
\[
    U(\essinf{\mu} f)
    \le \hat U(f)
    \le U(\esssup{\mu} f)\quad \text{for all }f\in L^\infty(\mu).
\]
By definition, $\hat U$ is also $\mu$-law-invariant and monotonic.\ Next, we prove continuity from below of $\hat U$.\ To that end, let $V\colon \Om\to [0,1]$ be continuous and uniform on $[0,1]$ under $\mu$.\ For $\de\in (0,1)$, $f\in L^\infty(\mu)$, and $v\in [0,1]$, define
\[
L_\de f(v):=\frac1\de \int_0^\de q_f(v-s)\, \d s,
\]
where $q_f(s):=q_f(0)$ for all $s\in (-\infty,0)$.\ For each $f\in L^\infty(\mu)$, the function $L_\de f$ is
continuous and nondecreasing with $q_f(0)\leq L_\de f\nearrow q_f$ as $\de\downarrow0$, which, by dominated convergence, implies that $L_\de f\to q_f$ in $L^1([0,1])$ as $\de\downarrow 0$.\ Since $V$ is uniform on $[0,1]$ under $\mu$,
\[
    q_{(L_\de f)(V)}=L_\de f,\quad \text{so that}\quad  (L_\de f)(V)\in\QQ_f.
\]
Now, let $(f_k)_{k\in \N}\subset L^\infty(\mu)$ and $f\in L^\infty(\mu)$ with $\|f-f_k\|_{L^1(\mu)}\to 0$ as $k\to \infty$.\ Using the Fr\'echet--Hoeffding bound \eqref{eq:quantile-contraction}, we find that $q_{f_k}\to q_f$ in $L^1([0,1])$ as $k\to \infty$.\ Let $g\in \QQ_f$.\ Since $L_\de f_k\to q_{f_k}$ in $L^1([0,1])$ as $\de\downarrow0$,
we may choose $\de_k\in(0,1)$ such that $q_k:=L_{\de_k}f_k$ satisfies
\[
    \|q_k-q_{f_k}\|_{L^1([0,1])}\leq \frac1k\quad \text{for all }k\in \N,
\]
and we define $g_k=(q_g\wedge q_k)(V)\in \QQ_{f_k}$ for all $k\in \N$.\ Since $q_g\leq q_f$, it follows that
\[
    0\le q_g-q_g\wedge q_k\le |q_f-q_k|\quad \text{for all }k\in \N,
\]
so that $p_\mu\big(q_g(V)-g_k\big)\to 0$ as $k\to \infty$.\ 

Now, if $(f_k)_{k\in \N}\subset L^\infty(\mu)$ is norm-bounded, it follows that $(g_k)_{k\in \N}\subset \Cb$ is  norm-bounded. In this case, $\mu$-law-invariance, the Fatou property, and monotonicity of $U$ imply that
\[
    U(g)=U\big(q_g (V)\big)
    \le\liminf_{k\to \infty}U(g_k)
    \le\liminf_{k\to \infty}\hat U(f_k).
\]
Taking the supremum over $g\in\QQ_f$ yields that $\hat U(f)\leq \liminf_{k\to \infty}\hat U(f_k)$.

Now, if $U$ is lower semicontinuous for the $L^1(\mu)$-seminorm on $\Cb$, the same reasoning implies the lower semicontinuity of $\hat U$ w.r.t.\ the $L^1(\mu)$-norm also for sequences $(f_k)_{k\in \N}\subset L^\infty(\mu)$ that are not norm-bounded.

Next, we prove that $\hat U(f)=U(f)$ for all $f\in \Cb$. If $g\in\Cb$ has a continuous quantile function, then $g\in\QQ_g$ and,
for all $h\in\QQ_g$,
\[
    U(h)=U\big(q_h(V)\big)\le U\big(q_g (V)\big)=U(g),
\]
so that $\hat U(g)=U(g)$.\ Now, let $f\in \Cb$.\ Then, by Lemma~\ref{lem:interval-minorants}, there exists a norm-bounded sequence $(g_k)_{k\in \N}\subset\QQ_f$ with $g_k\leq f$ for all $k\in \N$ and
\[
    \int_\Om f-g_k\,\d\mu=p_\mu(f-g_k)\to 0\quad \text{as }k\to \infty.
\]
Then, the monotonicity and the Fatou property of $U$ imply that
\[
    U(f) \le\liminf_{k\to \infty} U(g_k)\leq \limsup_{k\to \infty} U(g_k)\le U(f),
\]
which yields that $U(f)=\lim_{k\to \infty}U(g_k)$.\ 
Similarly, monotonicity and the Fatou property of $\hat U$ imply that $$\hat U(f)=\lim_{k\to \infty} \hat U(g_k)=\lim_{k\to \infty} U(g_k)=U(f).$$

In order to prove the uniqueness of the extension in (ii), let $\widetilde U\colon L^\infty(\mu)\to \R$ be a monotonic and $\mu$-law-invariant extension of $U$ that is continuous from below, and $f\in L^\infty(\mu)$.\ Since $(L_\de f)(V)\in \Cb$ for all $\de\in (0,1)$ and $(L_\de f)(V)$ increases to $q_f(V)$ $\mu$-a.s.\ as $\de\downarrow 0$, the $\mu$-law-invariance and the continuity from below of $\widetilde U$ imply that
\begin{equation}\label{eq.Utilde}
\widetilde U(f)=\widetilde U\big(q_f(V)\big)=\lim_{\de\downarrow 0}\widetilde U\big((L_\de f)(V)\big)=\lim_{\de\downarrow 0}U\big((L_\de f)(V)\big),
\end{equation}
so that $\widetilde U$ is uniquely determined by $U$.

It remains to prove that quasiconvexity or convexity of $U$ implies quasiconvexity or convexity of $\hat U$, respectively.\ To that end, let $f,g\in L^\infty(\mu)$ and $\th\in [0,1]$.\ Let $(\de_k)_{k\in \N}\subset (0,1)$ with $\de_k\downarrow 0$ as $k\to \infty$.\ Then, by Corollary \ref{lem:prescribed-quantiles} with $\si=0$, after potentially passing to subsequences, there exist norm-bounded sequences $(f_k)_{k\in \N}\subset \Cb$ and $(g_k)_{k\in \N}\subset \Cb$ with
\[
q_{f_k}=L_{\de_k}f\leq q_f\quad\text{and}\quad q_{g_k}=L_{\de_k}g\leq q_g \quad \text{for all }k\in \N,
\]
as well as $f_k\to f$ $\mu$-a.s.\ as $k\to \infty$ and $g_k\to g$ $\mu$-a.s.\ as $k\to \infty$.\ Using the Fatou property of $\hat U$, which is equivalent to continuity from below of $\hat U$ by Remark \ref{rem.cont.below.fatou}, $\mu$-law-invariance of $U$, and \eqref{eq.Utilde}, we thus obtain
\begin{align*}
    \hat U\big(\theta f+(1-\theta)g\big)
    &\leq \liminf_{k\to \infty} U\big(\th f_k+(1-\th)g_k\big)\leq \liminf_{k\to \infty}\max\{U(f_k),U(g_k)\}\\
    &=\lim_{k\to \infty}\max\big\{U\big((L_{\de_k}f)(V)\big),U\big((L_{\de_k}g)(V)\big)\big\}=\max\big\{\hat U(f),\hat U(g)\big\},
\end{align*}
if $U$ is quasiconvex, and
\begin{align*}
    \hat U\big(\theta f+(1-\theta)g\big)
    &\leq \liminf_{k\to \infty} U\big(\th f_k+(1-\th)g_k\big)\leq \liminf_{k\to \infty}\big(\theta U(f_k)+(1-\theta)U(g_k)\big)\\
    &=\lim_{k\to \infty}\Big(\theta U\big((L_{\de_k}f)(V)\big)+(1-\theta) U\big((L_{\de_k}g)(V)\big)\Big)\\
    &=\theta \hat U(f)+(1-\theta)\hat U(g),
\end{align*}
if $U$ is convex.\ The proof is complete.
\end{proof}

\begin{remark}\label{rem:pos.hom}
 We point out that \eqref{eq:quantile-extension} implies that $\hat U$ is \textit{positively homogeneous}, i.e.,
 \[
 \hat U(\al f)=\al \hat U(f)\quad \text{for all }\al\geq 0\text{ and }f\in L^\infty(\mu),
 \]
 if $U$ is \textit{positively homogeneous} (satisfies the same property restricted to $\Cb$), since $$q_{\al f}=\al q_f\quad \text{for all }\al\geq 0\text{ and }f\in L^\infty(\mu).$$ Moreover, $\hat U$ is \textit{cash additive}, i.e.,
 \[
 \hat U(f+c)=\hat U(f)+c\quad \text{for all }f\in L^\infty(\mu)\text{ and }c\in \R,
 \]
 if $U$ is \textit{cash additive} (satisfies the same property restricted to $\Cb$), since $$q_{f+c}=q_f+c\quad \text{for all }f\in L^\infty(\mu)\text{ and }c\in \R.$$ 
\end{remark}

\begin{example}
	The Fatou property in (i) cannot be replaced by continuity from below on $\Cb$.\ Choosing $\Om:=[0,1]$ and $\mu$ as the Lebesgue measure on $[0,1]$, the functional $U\colon \Cb\to\R$, given by $$U(f):=\min_{x\in[0,1]}f(x)\quad \text{for }f\in \Cb,$$ is monotonic, $\mu$-law-invariant, and continuous from below.\ Indeed, since $\supp\mu=[0,1]$, the minimum of a continuous function on $[0,1]$ equals its essential infimum by \eqref{eq:identity.essinf}.\ If $(f_k)_{k\in \N}\subset \Cb$ satisfies $f_k\nearrow f\in \Cb$ as $k\to \infty$,
	Dini's lemma gives uniform convergence and hence
	$U(f_k)\to U(f)$ as $k\to \infty$.\ However, defining $f_k(x):=\min\{kx,1\}$ for $k\in \N$ and $x\in [0,1]$, it follows that $(f_k)_{k\in \N}\subset \Cb$ increases
	to $1$ $\mu$-a.s., while $U(f_k)=0$ for all $k\in \N$ and $U(1)=1$.\ Hence, $U$ does not admit an extension to $L^\infty(\mu)$ that is continuous from below.
\end{example}

We also point out that the unique extension in Theorem \ref{thm:extension} depends on the reference measure as the following example shows.\

\begin{example}\label{ex:support-reference}
Let $\Om:=[0,1]$, and let $\mu$ again be Lebesgue measure on $[0,1]$.\ Let $(\xi_n)_{n\in \N}$ be i.i.d.\ under $\mu$ with
\[
0<\mu(\xi_1=0)=:a\neq 1-a=\mu(\xi_1=1)<1,
\]
and define
\[
\nu:=\mu\circ \bigg(\sum_{n\in \N} 2^{-n}\xi_n\bigg)^{-1}.
\]
Then, $\nu$ is an atomless Radon probability measure with full support, and $\mu$ and $\nu$ are mutually singular.\ In fact, the distribution function of $\nu$ is known as Lebesgue's singular function $L=L_a$.\ It is continuous and
strictly increasing on $[0,1]$ with $L'=0$ $\mu$-a.s., see \cite{Kawamura2011} for a detailed discussion.\ Now, consider 
$$U(f):=\max_{x\in[0,1]}f(x)\quad \text{for }f\in\Cb.$$ Since both $\mu$ and $\nu$ have full support, Lemma \ref{lem:support} implies that 
\[
 U(f)=\esssup{\mu} f=\esssup{\nu} f
 \qquad\text{for all }f\in\Cb.
\]
In particular, $U$ is $\mu$-law-invariant and $\nu$-law-invariant.\ For each $\rh\in\{\mu,\nu\}$, its unique extension in
Theorem~\ref{thm:extension} is given by
\[
 \hat U_\rh(f)=\esssup{\rh} f\quad\text{for } f\in L^\infty(\rh),
\]
since the right-hand side is monotonic, convex, continuous from below, and $\rh$-law-invariant.\ To see that these extensions are not the same, consider  a set $N\in \BB$ with $\mu(N)=0$ and $\nu(N)=1$.\ Then,
\[
 \hat U_\mu(\one_N)=0\neq 1= \hat U_\nu(\one_N).
\]
\end{example}

\section{Uniqueness of the reference measure}\label{sec:uniqueness}

On the space $\mathcal X$ of all bounded measurable functions on an arbitrary measurable space, \cite{Liebrich2024} shows that a
monotonic norm lower semicontinuous functional $U\colon \mathcal X\to \R$ can only have two distinct equivalent reference probabilities $\P$ and $\Q$ if it is of the form
\begin{equation}\label{eq:liebrich} 
 U(X)=H(\essinf{\P}X,\esssup{\P}X)\quad \text{for all }X\in \mathcal X.
\end{equation}
With the Fatou property, $U$ depends only on the essential supremum.

In this section, we investigate a similar question on the space $\Cb$.\ In the sequel, a \emph{reference measure}
of $U\colon\Cb\to\R$ is any atomless $\nu\in \ca_{+,r}^1$ such that $U$ is
$\nu$-law-invariant.\ 

\begin{remark}
In order to obtain a meaningful uniqueness result, the restriction to atomless measures as reference measures is necessary.\ In fact, let $\nu\in \ca_+^1$,
$x_0\in\Om$, $t\in \big(\frac12,1\big)$, and $\nu_t:=(1-t)\nu+t\de_{x_0}$.\ Since $t>\frac12$, $\nu_t\circ f^{-1}=\nu_t\circ g^{-1}$ implies that $f(x_0)=g(x_0)$ for all $f,g\in \Cb$.\ Subtracting $t\de_{f(x_0)}=t\de_{g(x_0)}$ from both laws
and dividing by $1-t$ yields $\nu\circ f^{-1}=\nu\circ g^{-1}$ for all $f,g\in \Cb$ with $\nu_t\circ f^{-1}=\nu_t\circ g^{-1}$.\ Hence, $\nu$-law-invariance of a functional $U\colon \Cb\to \R$ implies $\nu_t$-law-invariance of $U$.

If $\Om$ is separable, there are even atomic Radon probability measures under which every
functional $U\colon \Cb\to \R$ is law-invariant.\ Indeed, choose a dense sequence $(x_n)_{n\in\N}\subset \Om$ with $x_n\neq x_m$ for all $m,n\in \N$ with $m\neq n$, and define
$\nu=\sum_{n\in\N}2\cdot3^{-n}\de_{x_n}$.\ Let $f,g\in \Cb$.\ Then, $\nu\circ f^{-1}=\nu\circ g^{-1}$ implies $f(x_n)=g(x_n)$ for all $n\in \N$, see also Example \ref{ex:mon.necessary}.\ Since $f$ and $g$ are continuous and $(x_n)_{n\in\N}$ is dense in $\Om$, it follows that $f=g$ if $\nu\circ f^{-1}=\nu\circ g^{-1}$, so that every functional $U\colon \Cb\to \R$ is $\nu$-law-invariant.
\end{remark}

In contrast to \cite[Corollary 4 (ii)]{Liebrich2024}, where it is shown that the existence of two nonequivalent reference measures for a functional $U\colon \mathcal X\to \R$ forces $U$ to be constant, Example \ref{ex:support-reference} implies that a nonconstant functional $U\colon \Cb\to \R$  may admit two nonequivalent reference measures.\ On the other hand, one cannot simply invoke the results in \cite{Liebrich2024} since the extension of a law-invariant functional $U\colon \Cb\to \R$ to $\mathcal X$ depends on the reference measure, see again Example \ref{ex:support-reference}.\

As a consequence, a detailed analysis of law-invariant functionals on $\Cb$ is necessary in order to obtain similar results as in \cite{Liebrich2024}.\ In particular, the essential supremum and infimum in \eqref{eq:liebrich} will be replaced by the pointwise supremum and infimum over the support of the reference measure, which coincide with the essential supremum and infimum on $\Cb$ by Lemma \ref{lem:support}, respectively.

We start with the following auxiliary result for continuous functions with continuous quantile functions.

\begin{lemma}\label{lem:extrema-continuous-quantiles}
	Let $\nu\in\ca_{+,r}^1$ be atomless with $\mu\neq \nu$, $V\colon\Om\to[0,1]$ be continuous and uniform on $[0,1]$ under $\mu$, $U\colon\Cb\to \R$ be $\mu$-law-invariant, and define
	\[
	H(m,M):=U\big(m+(M-m)V\big)
	\quad\text{for } (m,M)\in D:=\big\{(a,b)\in\R^2\colon a\le b\big\}.
	\]
    \begin{enumerate}
    \item[a)] If $U$ is norm continuous and also $\nu$-law-invariant, then
	\begin{equation}\label{eq:unique-lebesgue}
	U(g)=H\big(q_g(0),q_g(1)\big)\quad \text{for all }g\in\Cb\text{ with }q_g\in C([0,1]).
	\end{equation}  
    \item[b)] If $U$ is monotonic, norm lower semicontinuous, and also $\nu$-law-invariant, then \eqref{eq:unique-lebesgue} holds as well.
    \end{enumerate}
\end{lemma}

\begin{proof}
	Let $U$ also be $\nu$-law-invariant, $V_\mu:=V$, and $V_\nu\colon \Om\to [0,1]$ be continuous and uniform on $[0,1]$ under $\nu$.\ In a first step, we assume that $U$ is norm continuous.\ This part of the proof
	uses only norm continuity and law-invariance.\ For a Borel probability law $\ga$ on $\R$ with
	bounded support, we denote its quantile function by $q_\ga$, with $q_\ga(0)$
	and $q_\ga(1)$ equal to the lower and upper endpoints of its support.
	
	Let $m,M\in\R$ with $m<M$ and $f\colon\Om\to[m,M]$ be Borel measurable.\ Then, by Lemma \ref{lem:approximation-regular.finite}, there exists a sequence  $(g_k)_{k\in \N}\subset\Cb$ with $\supp \big(\rh\circ g_k^{-1}\big)=[m,M]$ for all $k\in \N$ and $\rh\in \{\mu,\nu\}$ such that
    \begin{equation}\label{eq:Y-g_k}
     \int_\Om |f-g_k|\, \d \rh\to 0\quad \text{as }k\to \infty\text{ for }\rh\in \{\mu,\nu\}.
    \end{equation}
     Suppose that $\supp\big(\rh\circ f^{-1}\big)=[m,M]$ for $\rh\in \{\mu,\nu\}$, so that $\rh\circ f^{-1}$ has a continuous quantile $q_{f,\rh}$ with $q_{f,\rh}(0)=m$ and $q_{f,\rh}(1)=M$.\ By \eqref{eq:Y-g_k} and since $\supp\big(\rh\circ f^{-1}\big)=\supp\big(\rh\circ g_k^{-1}\big)$ for all $k\in \N$, it follows that $q_{g_k,\rh}(u)\to q_{f,\rh}(u)$ as $k\to \infty$ for all $u\in [0,1]$, where $q_{f,\rh}$ and $q_{g_k,\rh}$ denote the quantile of $f$ and $g_k$ under $\rh\in \{\mu,\nu\}$ for $k\in \N$, respectively. Since quantiles are nondecreasing and $q_{f,\rh}$ is continuous, it follows that
    \[
     \lim_{k\to \infty}\max_{u\in [0,1]}|q_{f,\rh}(u)-q_{g_k,\rh}(u)|=0\quad \text{for }\rh\in \{\mu,\nu\}.
    \]
    Using law-invariance and norm continuity of $U$ thus yields
	\[
	U(g_k)=U\big(q_{g_k,\rh}(V_\rh)\big)
	\to U\bigl(q_{f,\rh}(V_\rh)\big)\quad \text{as }k\to \infty\text{ for }\rh\in \{\mu,\nu\},
	\]
	so that
	\begin{equation}\label{eq:comparison-borel-payoff}
		U\big(q_{f,\mu}(V_\mu)\big)
		=U\big(q_{f,\nu}(V_\nu)\big).
	\end{equation}
	Now, fix $g\in\Cb$ with $q_g\in C([0,1])$, and set
	$m:=q_g(0)$ and $M:=q_g(1)$. If $m=M$, then $g=m$ $\mu$-a.s., and therefore $U(g)=U(m)=H(m,m)$ by $\mu$-law-invariance of $U$.\ Suppose that $m<M$. Let $\al$ be the uniform distribution on $[m,M]$ and
	let $\be:=\mu\circ g^{-1}$. Both laws have support $[m,M]$, and, for $t\in[0,1]$, we define
	\[
	\ga_t:=(1-t)\al+t\be\quad\text{and}\quad
	j_\rh(t):=U\big(q_{\ga_t}(V_\rh)\big),
	\quad \text{for }\rh\in\{\mu,\nu\}.
	\]
     Since $\supp\alpha=\supp\beta=[m,M]$, it follows that $\supp\gamma_t=[m,M]$ for all $t\in[0,1]$.\ Hence, by Lemma \ref{lem:quantiles} a), $q_{\gamma_t}\in C([0,1])$ with $q_{\gamma_t}(0)=m$ and $q_{\gamma_t}(1)=M$, so that $q_{\gamma_t}(V_\rho)\in \Cb$ and $j_\rho(t)$ is well-defined for $\rho\in\{\mu,\nu\}$ and $t\in [0,1]$.\
     By the same reasoning as before, we have
    \[
    \lim_{s\to t}\max_{u\in [0,1]}|q_{\ga_t}(u)-q_{\ga_s}(u)|=0\quad \text{for all }t\in [0,1],
    \]
   so that $j_\rh$ is continuous for $\rh\in \{\mu,\nu\}$.
   
    Since $\mu\neq \nu$, there exists a set $A_0\in \BB$ with $\mu(A_0)\neq \nu(A_0)$.\ Replacing $A_0$ by its complement if necessary, we may assume that $a:=\mu(A_0)<\nu(A_0)=:b$, and choose $\ep\in \big(0,\frac{b-a}2\big)$.\ Since $\mu$ and $\nu$ are atomless with $$\mu(A_0^{\rm c})=1-a\geq b-a>\ep\quad\text{and}\quad\nu(A_0)=b> \frac{b+a}{2}>\ep,$$ there exist $C,D\in \BB$ with $C\subseteq A_0^{\rm c}$, $D\subseteq A_0$, and $\mu(C)=\nu(D)=\ep$.\ Now, define $A:=(A_0\setminus D)\cup C$, $p:=\mu(A)$, and $r:=\nu(A)$.\ Then,
\[
0<\ep\leq \mu(A_0\setminus D)+\ep=p\leq a+\ep<b-\ep\leq b-\ep+\nu(C)=r\leq 1-\ep<1,
\]
so that $0<p<r<1$.\ Then, by
	Lemma~\ref{lem:uniform-two-measures} for the partition $A_1:=A$, $A_2:=A^{\rm c}$, and $A_n:=\emptyset$ for $n\in \N$ with $n\geq 3$, there exists a Borel measurable function $W\colon \Om\to [0,1]$ that is uniform on $[0,1]$, conditionally on $A$ and $A^c$, under both
	measures $\mu$ and $\nu$.
	
	For $s,t\in[0,1]$, the Borel measurable function
	\[
	f:=q_{\ga_s}(W)\one_A+q_{\ga_t}(W)\one_{A^c}
	\]
	satisfies 
	\[
	\rh\circ f^{-1}=\rh(A)\ga_s+(1-\rh(A))\ga_t
	=\ga_{\rh(A)s+(1-\rh(A))t}
	\quad\text{for }\rh\in\{\mu,\nu\}.
	\]
	Both laws have support $[m,M]$, so that
	\eqref{eq:comparison-borel-payoff} yields
	\[
	j_\mu\bigl(ps+(1-p)t\bigr)
	=j_\nu\bigl(rs+(1-r)t\bigr)
	\quad\text{for all }s,t\in[0,1],
	\]
	which, taking $s=t$, first yields that $j_\mu(t)=j_\nu(t)=:j(t)$ for all $t\in [0,1]$, and then, by continuity of $j$, $j(s)=j(t)$ for all $s,t\in [0,1]$.\ By $\mu$-law-invariance of $U$, we thus obtain
	\[
	U(g)=j_\mu(1)=j(1)=j(0)=j_\mu(0)=U\big(m+(M-m)V\big)=H(m,M).
	\]
	This proves the claim in part a).\ In order to prove the claim in b), now suppose that $U$ is monotonic and norm lower semicontinuous.\ For $s>0$, let
	\[
	U_s(f):=\frac1s\int_0^s U(f-t)\,\d t
	\quad \text{for }f\in\Cb.
	\]
    Then, using the monotonicity, lower semicontinuity, and law-invariance of $U$, one readily verifies that $U_s$ is monotonic, norm continuous, and law-invariant w.r.t.\ $\mu$ and $\nu$ with $U_s(f)\to U(f)$ as $s\downarrow 0$ for all $f\in\Cb$.\ By the previous step, we thus obtain that
	\[
	U_s(g)=U_s\big(m+(M-m)V\big)\quad \text{for all }s>0.
	\]
	Letting $s\downarrow0$ proves the representation for $U$.
\end{proof}

Observe that the function $H\colon D\to \R$ in Lemma \ref{lem:extrema-continuous-quantiles} is lower semicontinuous if $U$ is norm lower semicontinuous.\ If $U$ is norm continuous, then $H$ is continuous.\ Moreover, $H$ is nondecreasing if $U$ is monotonic.

\begin{theorem}\label{thm:extrema}
	Let $U\colon\Cb\to\R$ be monotonic, norm lower semicontinuous, and
	$\mu$-law-invariant. Then, the following are equivalent:
	\begin{enumerate}
		\item[(i)] $U$ has a reference measure\footnote{Recall that every reference measure is, by definition, an atomless Radon probability measure.} distinct from $\mu$,
		\item[(ii)] For all $f,g\in\Cb$ with $q_f(0)=q_g(0)$ and
		$q_f(1)=q_g(1)$, one has $U(f)=U(g)$.
	\end{enumerate}
	If $U$ also has the Fatou property, in particular if $U$ is
	quasiconvex, these conditions are equivalent to
	\begin{enumerate}
		\item[(iii)] $U(f)=U\big(q_f(1)\big)$ for all $f\in\Cb$.
	\end{enumerate}
	Under {\rm(ii)}, if $U$ is nonconstant, its reference measures are
	exactly the atomless Radon probabilities with support $\supp\mu$.
\end{theorem}

\begin{proof}
	Assume {\rm(i)}, and let $H$ be as in
	Lemma~\ref{lem:extrema-continuous-quantiles}. Fix $f,g\in\Cb$ with $m:=q_f(0)=q_g(0)$ and $M:=q_f(1)=q_g(1)$.\ If $m=M$, it follows that $U(f)=U(g)=U(m)=U(M)$.\ 
	Otherwise, fix $0<\ep<M-m$. The open sets
	$E_-=\{f<m+\ep\}$ and $E_+=\{g>M-\ep\}$ have positive $\mu$-measure.\ By Lemma~\ref{lem:uniform}, we may therefore choose continuous functions $V_-\colon \Om\to [0,1]$ and $V_+\colon \Om\to[0,1]$ that are uniform on $[0,1]$ under $\mu(\,\cdot\,| E_-)$ and $\mu(\,\cdot\,| E_+)$,
	respectively. Define
	\[
	h_-=(f-\ep)\vee\big(m+(M-m-\ep)V_-\big)\quad\text{and}\quad
	h_+=g\wedge\bigl(m+(M-m-\ep)V_+\bigr).
	\]
	Both functions take values in $[m,M-\ep]$ $\mu$-a.s.\ Conditionally on $E_-$ and $E_+$, the functions
	$h_-$ and $h_+$ are uniform on $[m,M-\ep]$, respectively, so that both $\mu$-laws have support $[m,M-\ep]$ and continuous quantiles.\ By monotonicity of $U$ and Lemma \ref{lem:extrema-continuous-quantiles}, we thus obtain that
	\begin{equation}\label{eq.ineq}
	U(f-\ep)\le U(h_-)=H(m,M-\ep)=U(h_+)\le U(g).
	\end{equation}
	Letting $\ep\downarrow0$ and using norm lower semicontinuity of $U$ yields
	$U(f)\le U(g)$. By a symmetry argument, it follows that $U(f)=U(g)$, which proves (ii).\ In particular, \eqref{eq.ineq} yields that $$U(f)=H\big(q_f(0),q_f(1)\big)\quad\text{for every }f\in\Cb.$$
	
	Conversely, under (ii), any atomless Radon probability with
	support $\supp\mu$ is a reference measure.\ Choose a Borel
	set $A\in \BB$ with $0<\mu(A)<1$.\ Then, the probability with density
	$\tfrac{1+\one_A}{1+\mu(A)}$ relative to $\mu$ is an equivalent
	atomless Radon probability distinct from $\mu$, which implies (i).
	
	Suppose that (ii) holds and $U$ has the Fatou property. For $f\in \Cb$
	with extrema $m:=q_f(0)<q_f(1)=:M$ and $k\in \N$, let $h_k=m+(M-m)(kV\wedge1)$, where $V\colon \Om\to [0,1]$ is continuous and uniform on $[0,1]$ under $\mu$.\ Then, the sequence $(h_k)_{k\in \N}\subset \Cb$ is norm-bounded with $\supp\big(\mu\circ h_k^{-1}\big)=[m,M]$ for all $k\in \N$ and $h_k\to M$ $\mu$-a.s.\ as $k\to \infty$. Lemma \ref{lem:quantiles} a), the Fatou property, (ii), and the monotonicity of $U$ thus imply
	\[
    U(M)\le\liminf_{k\to\infty}U(h_k)=U(f)\le U(M).
	\]
	This proves (iii),
	and (iii) implies (ii).\ Under quasiconvexity, the Fatou
	property follows from Theorem~\ref{thm:main}.
	
	Finally, suppose that $U$ is nonconstant and has a second reference
	measure $\nu$. Monotonicity and nonconstancy of $U$ yield constants $m,M\in \R$ with $m<M$ and
	$U(m)<U(M)$.\ If
	$x\in\supp\mu\setminus\supp\nu$, take $y\in\supp\mu\setminus \{x\}$. By Lemma \ref{lem:compact-open}, there exists a continuous function $h\colon \Om\to [0,1]$  with $h(x)=1$ and $h(z)=0$ for all  $z\in \supp\nu\cup\{y\}$.\ The functions
	$m+(M-m)h$ and $M-(M-m)h$ have common $\mu$-essential extrema $m,M$, but
	are $\nu$-almost surely equal to $m$ and $M$, respectively.\ This
	contradicts (ii) and $\nu$-law-invariance. Interchanging
	$\mu$ and $\nu$ yields $\supp\mu=\supp\nu$.
\end{proof}

\begin{corollary}\label{cor:unique-lebesgue}
	Suppose that $U\colon\Cb\to\R$ is $\mu$-law-invariant with
	$U(f_k)\to U(f)$ as $k\to \infty$ for every norm-bounded sequence $(f_k)_{k\in \N}\subset\Cb$ and $f\in \Cb$ with $f_k\to f$ $\mu$-a.s.\ as $k\to \infty$.\ Then, $\mu$ is the
	unique reference measure of $U$ if and only if $U$ is nonconstant.
\end{corollary}

\begin{proof}
First, assume that $U$ is constant.\ Then, $U$ satisfies condition (ii) in Theorem \ref{thm:extrema}, which implies that $U$ has a reference measure distinct from $\mu$.

Now, assume that $U$ has a reference measure distinct from $\mu$.\ By assumption, $U$ is norm continuous, so that, by Lemma \ref{lem:extrema-continuous-quantiles} a),
\[
U(g)=H\big(q_g(0),q_g(1)\big)\quad \text{for all }g\in \Cb\text{ with }q_g\in C([0,1]).
\]
Let $m,M\in \R$ with $m<M$, $V\colon \Om\to [0,1]$ be continuous and uniform on $[0,1]$ under $\mu$, see Lemma \ref{lem:uniform}, and
\[
g_k:=M-(M-m)(kV\wedge 1)\quad \text{and}\quad h_k:=m+(M-m)(kV\wedge 1)
\]
for all $k\in \N$.\ Then, the sequences $(g_k)_{k\in \N}\subset \Cb$ and $(h_k)_{k\in \N}\subset \Cb$ are norm-bounded with $g_k\to m$ $\mu$-a.s.\ as $k\to \infty$ and $h_k\to M$ $\mu$-a.s.\ as $k\to \infty$.\ Moreover, for all $k\in \N$, $$\supp \big(\mu\circ g_k^{-1}\big)=[m,M]=\supp \big(\mu\circ h_k^{-1}\big).$$ Hence, by Lemma \ref{lem:quantiles} a), Lemma \ref{lem:extrema-continuous-quantiles} a), and the continuity assumption on $U$,
\[
U(m)=\lim_{k\to \infty}U(g_k)=H(m,M)=\lim_{k\to \infty}U(h_k)=U(M),
\]
which proves that $H\equiv c:=U(0)$, and therefore $U(g)=c$ for all $g\in \Cb$ with $q_g\in C([0,1])$ by \eqref{eq:unique-lebesgue}. Now, let $f\in \Cb$.\ Then, by Lemma \ref{lem:interval-minorants}, after potentially passing to a subsequence, there exists a norm-bounded sequence $(g_k)_{k\in \N}$ with $q_{g_k}\in C([0,1])$ for all $k\in \N$ and $g_k\to f$ $\mu$-a.s.\ as $k\to \infty$, so that, by the continuity assumption on $U$,
\[
U(f)=\lim_{k\to \infty} U(g_k)=c.
\]
The proof is complete.
\end{proof}

Theorem \ref{thm:extrema} shows that, in the quasiconvex case, $\mu$ is the unique reference measure of $U$
if and only if $U(f)<U\big(q_f(1)\big)$ for some $f\in\Cb$.\ Under cash
additivity and $U(0)=0$, condition (iii) reads as $U(f)=q_f(1)$.\
Without quasiconvexity, both endpoints can enter, even under cash
additivity, as the example $$U(f):=\frac{q_f(0)+q_f(1)}2, \quad \text{for }f\in \Cb,$$ shows.

Interestingly, for quasiconvex and norm lower semicontinuous functionals, the results in  \cite{Liebrich2024} on the space $\mathcal X$ do not require monotonicity, see \cite[Theorem 20]{Liebrich2024} and the discussion thereafter.\ The following example shows that, replacing $\mathcal X$ by $\Cb$, monotonicity cannot be omitted in  Theorem \ref{thm:extrema}.

\begin{example}\label{ex:reference-without-monotonicity}
	Let $\Om:=[-1,1]\setminus\{0\}$, $p\in (0,1)$, and $$\mu_p(B):=p\la\big(B\cap [-1,0)\big)+(1-p)\la\big(B\cap (0,1]\big)\quad \text{for }B\in \BB,$$
    where $\la$ is the Lebesgue measure on $[-1,1]$.\ Then, $\mu_p$ is 
	an atomless Radon probability measure on $\Om$.\ Let $e:=-\one_{[-1,0)}+\one_{(0,1]}$, and define
	\[
	U(f):=1\wedge\|f-e\|_\infty\quad \text{for all }f\in\Cb.
	\]
	Then, $U$ is $1$-Lipschitz w.r.t.\ $\|\cdot\|_\infty$. For $0\le t<1$, its sublevel set at $t$ is the closed $\|\cdot\|_\infty$-ball of radius $t$ around $e$. All other sublevel sets
	are empty or all of $\Cb$, so that $U$ is quasiconvex.\ However, $U$ is not monotonic since $-1\le e$ and $U(-1)=1>0=U(e)$.
	
	Let $(f_k)_{k\in \N}\subset \Cb$ be norm-bounded with $f_k\to f$ $\mu_p$-a.s.\ as $k\to \infty$.\ Then,
	\[
	1\wedge|f-e|=\lim_{k\to \infty}1\wedge|f_k-e|\le\liminf_{k\to\infty}U(f_k)
	\qquad \mu_p\text{-a.s.},
	\]
	which implies that $U(f)\leq \liminf_{k\to\infty}U(f_k)$, so that $U$ satisfies the
	Fatou property.
	
	For $ t\in [0,1)$,
	let $I_t^-=[-1-t,-1+t]$ and $I_t^+=[1-t,1+t]$.\ Then, for $p\neq\frac12$ and $f\in \Cb$, we have
	\[
	U(f)\le t
	\quad\iff\quad
	\mu_p\big(f^{-1}(I_t^-\cup I_t^+)\big)=1\ \text{ and }\ \mu_p\big(f^{-1}(I_t^-)\big)=p.
	\]
	 Clearly, the left-hand side implies the right-hand side.\ On the other hand, if $\mu_p\big(f^{-1}(I_t^-\cup I_t^+)\big)=1$, it follows that $f(\Om)\subset I_t^-\cup I_t^+$.\ Since $f$ is continuous and $p\neq \frac12$, it follows that $f^{-1}(I_t^-)= [-1,0)$.\ Therefore, $U$ is $\mu_p$-law-invariant for all $p\neq \frac12$.\ Thus, even in the presence of distinct
	equivalent reference measures, quasiconvexity and the Fatou property
	do not imply (ii) of Theorem~\ref{thm:extrema} in the absence
	of monotonicity.
\end{example}

\begin{remark}\label{rem:range-reference}
	If $\supp\mu$ is connected and $U$ is norm continuous, the
	equivalence of (i) and (ii) in Theorem~\ref{thm:extrema}
	holds without monotonicity. Indeed, the support of every $\mu$-law of a continuous
	function $f$ is an interval, since $\overline{f(\supp\mu)}$ is
	connected.\ The proof of
	Lemma~\ref{lem:extrema-continuous-quantiles} for norm continuous $U$ uses only norm continuity
	and law-invariance, so (i) implies (ii).
	The converse uses only the dependence on the extrema.
\end{remark}

\section{Elicitation of the reference measure}\label{sec:elicitation}

Suppose that the values of $U\colon\Cb\to\R$ are given and that the
atomless Radon reference probability is unknown.\  Following \cite[Theorem~3.1]{LiebrichWang}, we consider the lower and upper supporting sets
\begin{align*}
 \LL(U)&:=\bigg\{\nu\in\ca_r\colon\int_\Om f\,\d\nu\le U(f)
                           \text{ for all }f\in\Cb\bigg\}\quad \text{and}\\
 \HH(U)&:=\bigg\{\nu\in\ca_r\colon\int_\Om f\,\d\nu\ge U(f)
                           \text{ for all }f\in\Cb\bigg\},\;\; \text{respectively}.
\end{align*}
We order signed measures $\nu_1,\nu_2\in \ca$ by $\nu_1\le\nu_2$ if $\nu_1(B)\le\nu_2(B)$ for every set $B\in \BB$.\ For signed Radon measures this order can be tested by integration
against nonnegative $f\in\Cb$, using Lemma \ref{lem:approximation-regular.finite} to approximate $\one_B$, for $B\in \BB$, $(|\nu_1|+|\nu_2|)$-a.e.\ with a sequence of continuous functions $\Om\to [0,1]$.\

Observe that \cite[Theorem~3.1]{LiebrichWang} assumes the domain of the law-invariant functional to be law-invariant, i.e., it contains every bounded Borel measurable function with the same $\mu$-law as one of its elements.\ This assumption cannot be dropped as \cite[Example~3.5]{LiebrichWang} shows.\ Since $\Cb$ does not have this property, their result cannot be applied directly to functionals on $\Cb$.\ In the proofs of the following two theorems, we therefore extend $U$ to the smallest $\mu$-law-invariant set $\DD$ of bounded Borel measurable functions that contains $\Cb$, and show that the relevant extrema of the sets $\LL(U)$ and $\HH(U)$ do not change when passing from $U$ to its extension.\ We give two sufficient conditions for this to be the case. The first is the Fatou property, and the second is monotonicity.

\begin{theorem}\label{thm:elicitation}
Let $U\colon\Cb\to\R$ be $\mu$-law-invariant with the Fatou property. If $\HH(U)$ has an infimum $\eta\in \ca_r$, then $\eta=c\mu$ for
some $c\in\R$.\ If $\eta\ne0$, then $\mu=\eta/\eta(\Om)$.
\end{theorem}

\begin{proof}
Let $\nu\in\HH(U)$. For a $\mu$-null set $N\in \BB$, choose a sequence $(h_k)_{k\in \N}$ of continuous functions $\Om\to [0,1]$ 
approximating $\one_N$ $(\mu+|\nu|)$-a.e., see Lemma \ref{lem:approximation-regular.finite}.
Since $\mu(N)=0$, for all $t\in\R$ we have $th_k\to0$ $\mu$-a.s.\ as $k\to \infty$.\ Thus,
$$t\nu(N)\le-\liminf_{k\to \infty} U(-th_k)\le -U(0)\quad \text{for all }t\in \R,$$ which implies that $\nu(N)=0$, and therefore $\nu\ll\mu$.

Consider the set $\DD$ of all bounded and Borel measurable functions $f\colon \Om\to \R$ with $f\sim_\mu g$ for some $g\in \Cb$, and define $\overline U(f):=U(g)$ for such functions $f$ and $g$.\ Both $\DD$ and $\overline U$ are invariant under equality in
$\mu$-law.\

Let $f\in \DD$ and $g\in \Cb$ with $f\sim_\mu g$.\ By Lemma~\ref{lem:interval-minorants}, there exists a norm-bounded sequence $(g_k)_{k\in \N}\subset \Cb$ with $q_{g_k}\in C([0,1])$ for all $k\in \N$ and $p_\mu(g-g_k)\to 0$ as $k\to \infty$, so that, by the Fr\'echet--Hoeffding bound \eqref{eq:quantile-contraction}, $q_{g_k}\to q_g=q_f$ in $L^1([0,1])$ as $k\to \infty$.\ Hence, by Corollary~\ref{lem:prescribed-quantiles} with $\si=0$, there exists a norm-bounded sequence $(f_k)_{k\in \N}\subset \Cb$ with $q_{f_k}=q_{g_k}$, i.e., $f_k\sim_\mu g_k$, for all $k\in \N$ and $\int_\Om |f-f_k|\, \d \mu\to 0$ as $k\to \infty$.\ After passing to a subsequence, we may assume that $(f_k)_{k\in \N}$ and $(g_k)_{k\in \N}$ converge $\mu$-a.e.\ to $f$ and $g$, respectively.\ Since $\nu\ll\mu$, we thus obtain
\[
 -\int_\Om f\,\d\nu
   =-\lim_{k\to\infty}\int_\Om f_k\,\d\nu
   \le-\limsup_{k\to\infty}U(g_k)\le -U(g)=-\overline U(f),
\]
which implies that $\int_\Om f\,\d\nu\geq \overline U(f)$.\ 

Conversely, every $\nu\in \ca$ with $\int_\Om f\,\d\nu\geq \overline U(f)$ for all $f\in \DD$ is absolutely continuous with respect to $\mu$.\
Indeed, for a $\mu$-null set $N\in \BB$, the function $t\one_N$ belongs to $\DD$
and has value $U(0)$ for every $t\in\R$, which implies that $\nu(N)=0$.\ Moreover, such a measure is Radon, since its total variation is absolutely
continuous with respect to the finite Radon measure $\mu$, so that $\nu\in \HH(U)$.\ 

We have therefore shown that 
\[
 \HH(U)=\bigg\{\nu\in\ca\colon\int_\Om f\,\d\nu\ge \overline U(f)
                           \text{ for all }f\in\DD\bigg\}=:\overline \HH.
\]
To apply \cite[Theorem~3.1 (ii)]{LiebrichWang}, we check that the infimum $\eta \in \ca_r$ of $\HH(U)$
is also the infimum of $\overline \HH$ in $\ca$.\ To that end, let $\nu_0\in\ca$ be any lower bound of $\HH(U)$ and fix 
$\nu\in \HH(U)$. Observe that $\HH(U)$ is nonempty since its infimum exists.\ Then, $\nu_0\vee\eta$ is a lower bound of $\HH(U)$ in $\ca$ and
$0\le(\nu_0\vee\eta)-\eta\leq \nu-\eta$.\ Since $\nu-\eta\in \ca_{+,r}$, it follows that $(\nu_0\vee\eta)-\eta$ is Radon by Lemma \ref{lem:abs-cont-radon}, and thus also $(\nu_0\vee\eta)$ is Radon.\ Maximality of $\eta$ yields $\eta\ge\nu_0\vee\eta\ge\nu_0$. Now, \cite[Theorem~3.1 (ii)]{LiebrichWang} gives $\eta=c\mu$ with a constant $c\in \R$.
\end{proof}

Theorem~\ref{thm:elicitation} gives at most one atomless Radon reference measure satisfying the
stated semicontinuity property when the extremum is nonzero.\ If
law-invariance is unknown, the normalised measure gives a candidate
whose law-invariance must still be checked.

\begin{theorem}\label{thm:monotone-elicitation}
Let $U\colon\Cb\to\R$ be monotonic and $\mu$-law-invariant.
Whenever $\sup\LL(U)$ or $\inf\HH(U)$ exists in $\ca_r$, it is a nonnegative multiple of $\mu$.\ A nonzero extremum $\eta\in \ca_r$ determines
the unique atomless Radon reference measure by $\mu=\frac{\eta}{\eta(\Om)}$.
\end{theorem}

\begin{proof}
Consider again the domain $\DD$, the extension $\overline U$, and the upper supporting set $\overline\HH$ of $\overline U$ from the proof of Theorem~\ref{thm:elicitation}, and define the lower supporting set $\overline\LL$ of $\overline U$ in
$\ca$ analogously.\ Testing against
$t\one_N$ for $\mu$-null sets $N\in \BB$ shows that every element of $\overline \LL$ or $\overline \HH$
is absolutely continuous with respect to $\mu$ and hence Radon by Lemma \ref{lem:abs-cont-radon}.\ As a consequence,
$\overline\LL\subset\LL(U)\subset \ca_{+,r}$ and $\overline\HH\subset\HH(U)\subset \ca_{+,r}$ due to monotonicity of $U$.

Let $\nu\in \ca_{+,r}$ and $g\in \Cb$.\ By Lebesgue's decomposition theorem, we may write $\nu=X \mu+\si$, where $X\in L^1(\mu)$ with $X\geq 0$ and $\si\in \ca_+$ singular to $\mu$.\ Since $\si\ll\nu$, the measure $\si$ is Radon by Lemma \ref{lem:abs-cont-radon}.\ Let $s:=\si(\Om)$ and $f\colon \Om\to \R$ be bounded and Borel measurable with $f\sim_\mu g$.\ Then, Lemma~\ref{lem:interval-minorants} and Corollary~\ref{lem:prescribed-quantiles} give
\begin{align*}
 \int_\Om f\cdot X\,\d\mu+s\esssup{\mu} g&\le U(g)
                                     &&\text{if }\nu\in\LL(U),\text{ and }\\
 \int_\Om f\cdot X\,\d\mu+s\essinf{\mu}g&\ge U(g)
                                     &&\text{if }\nu\in\HH(U).
\end{align*}
Indeed, in the first case, Lemma~\ref{lem:interval-minorants} yields a norm-bounded sequence $(g_k)_{k\in \N}\subset \Cb$ with $g_k\leq g$ and $q_{g_k}\in C([0,1])$ for all $k\in \N$ and $g_k\to g$ in $L^1(\mu)$ as $k\to \infty$.\ Then, by the Fr\'echet--Hoeffding bound \eqref{eq:quantile-contraction}, $q_{g_k}\to q_g=q_f$ in $L^1([0,1])$ and, since $g_k\leq g$ for all $k\in \N$ and $g_k\to g$ in $\mu$-probability, $q_{g_k}(1)=\esssup{\mu} g_k\to \esssup{\mu} g$ as $k\to \infty$.\ Hence, by Corollary~\ref{lem:prescribed-quantiles}, there exists a norm-bounded sequence $(f_k)_{k\in \N}\subset \Cb$ with $q_{f_k}=q_{g_k}$, i.e., $f_k\sim_\mu g_k$, for all $k\in \N$, $f_k\to f$ in $L^1(\mu)$, and $f_k\to \esssup{\mu} g$ in $L^1(\si)$ as $k\to \infty$.\ Then, $\int_\Om f_k\,\d\nu\le U(f_k)=U(g_k)\le U(g)$ for all $k\in \N$, and the integrals converge by uniform boundedness and the choice of the sequence $(f_k)_{k\in \N}$.\ The second case follows analogously using $g=-(-g)$.\ For every random variable $Y\colon \Om\to [0,\infty)$ with $\int_\Om Y\,\d\mu=1$, we have $$\int_\Om f\cdot Y\,\d\mu\in [\essinf{\mu}g,\esssup{\mu} g]$$ since $f\sim_\mu g$.
We may therefore replace the singular part $\si$ by $sY\mu$ and obtain
\[
 (X+sY)\mu\in\overline\LL\quad\text{if }\nu\in\LL(U),\quad \text{and}\quad
 (X+sY)\mu\in\overline\HH\quad\text{if }\nu\in\HH(U).
\]
If $\LL(U)$ has an upper bound $\eta\in \ca_r$, the singular part of each $\nu\in\LL(U)$ is zero.\
Indeed, let $n\in \N$ and $A_1,\ldots, A_n\in \BB$ be pairwise disjoint with $\mu(A_i)>0$ for $i=1,\ldots, n$ and $\Om=\bigcup_{i=1}^nA_i$. Testing $\eta\ge(X+sY_i)\mu$ against $A_i$ with
$Y_i=\frac{\one_{A_i}}{\mu(A_i)}$ and summing over $i=1,\ldots, n$ gives
$\eta(\Om)\ge\int_\Om X\,\d\mu+ns$, which yields $s=0$ as $n\to \infty$.\ Thus
$\overline\LL=\LL(U)$ whenever the latter has a supremum.\ 

For the upper supporting sets, let $\et\in\ca_{r}$ be any lower bound of
$\overline\HH$ and $\nu=X\mu+\si\in\HH(U)$.\ For each set $B\in \BB$ with
$\mu(B)<1$, take $Y=\frac{\one_{B^{\rm c}}}{\mu(B^{\rm c})}$.\ The inequality
$\et\le(X+sY)\mu$ gives $\et(B)\le\int_B X\,\d\mu$.\ Splitting
a set of full measure into two sets of smaller measure proves this
bound for every $B\in \BB$. Thus, $\et\le X\mu\le\nu$.\ The two upper
supporting sets thus have the same lower bounds and hence the same infimum whenever it exists.

As shown in the proof of Theorem~\ref{thm:elicitation}, an infimum (and, analogously, a supremum) in
$\ca_{r}$ of a nonempty family of Radon measures is also its infimum (supremum)
in $\ca$.\ The domain $\DD$ and $\overline U$ satisfy the hypotheses of
\cite[Theorem~3.1]{LiebrichWang}.\ The extrema are therefore scalar
multiples of $\mu$. Positivity of the supporting measures gives
nonnegative multiples.\ The extremum depends only on $U$,
so normalising a nonzero extremum gives every atomless Radon reference measure of $U$.
\end{proof}

We conclude this section with an example that shows that the monotonicity assumption in Theorem~\ref{thm:monotone-elicitation} cannot be dropped.

\begin{example}\label{ex:supporting-extremum}
Let $\Om=[-1,0)\cup (0,1]$ and $\mu=\mu_p$ as in Example \ref{ex:reference-without-monotonicity} with $p\in (0,1)\setminus\big\{\frac12\big\}$.\ Let $\eta:=\mu\big(\,\cdot\,|(0,1]\big)$, and define
\[
 U(f):=\sup\bigg\{\int_\Om g\,\d\eta\colon g\in\Cb,\ g\sim_\mu f\bigg\}\quad \text{for all }f\in \Cb.
\]
 Then, $U$ is $\mu$-law-invariant, positively homogeneous,
and cash additive, see Remark \ref{rem:pos.hom}, with $\eta\in\LL(U)$. Let $f\in \Cb$ with $f\ge0$.\ Then, every $g\in \Cb$ with $g\sim_\mu f$ is
$\mu$-a.s.\ nonnegative and $\eta\le\tfrac{1}{1-p}\mu$.\ Hence,
$U(-f)\le0$ and $U(f)\le\tfrac{1}{1-p}\int_\Om f\,\d\mu$. 

Now, let $\nu\in \LL(U)$.\ Testing against
$-f$ and $f$ gives $0\le\nu\le\tfrac{1}{1-p}\mu$ for every $\nu\in\LL(U)$. Testing against constant functions gives $\nu(\Om)=1$.
Every $g\in \Cb$ with $g\sim_\mu\one_{[-1,0)}$ takes only the values zero and one, and is therefore constant on $[-1,0)$ and $(0,1]$.
Since $[-1,0)$ and $(0,1]$ have different mass under $\mu$, it follows that 
$g=\one_{[-1,0)}$. Thus, $U(\one_{[-1,0)})=0$, and therefore $\nu\big([-1,0)\big)=0$.\ It follows that
$\nu\le\eta$ and therefore $\nu=\eta$ since both measures have the same total mass.\ We have therefore shown that
$\LL(U)=\{\eta\}$, although $\mu$ is an atomless reference measure and
$\eta\big([-1,0)\big)=0<\mu\big([-1,0)\big)$.\

In fact, $\eta$ fails to be a reference measure for $U$.\ Let $$f(x):=\Big(1-\tfrac2{1-p}\dist\big(x,-\tfrac12\big)\Big)\vee 0\quad\text{and}\quad g(x):=\Big(1-\tfrac2p\dist\big(x,\tfrac{p}2\big)\Big)\vee 0 \quad \text{for }x\in \Om.$$
Then, $g\sim_\mu f$. Integrating $g$ against $\eta$ gives $U(f)=U(g)\ge\frac{p}2$,
whereas $f=0$ $\eta$-a.s.\ and $U(0)=0$.\ Observe that $U$ fails to be monotonic, since $$0\leq f\leq \one_{[-1,0)}\quad \text{and} \quad U(f)\geq \tfrac{p}{2}>0=U\big(\one_{[-1,0)}\big),$$
so that Theorem \ref{thm:monotone-elicitation} does not apply.
\end{example}

\appendix

\section{Auxiliary results}\label{sec:auxiliary}

 We report the following well-known fact for completely regular Hausdorff spaces.\

\begin{lemma}\label{lem:compact-open}
For every open set $O\subseteq\Om$ and every compact set $C\subseteq O$, there exists a continuous function $f\colon \Om\to [0,1]$ with $f(x)=1$ for all $x\in C$ and $f(y)=0$ for all $y\in \Om\setminus O$. 
\end{lemma}

\begin{proof}
 If $C=\emptyset$, one may simply choose $f\equiv 0$.\ Therefore, assume that $C\neq \emptyset$.\ Since $\Om$ is completely regular, for all $x\in C$, there exists a continuous function $f_{x}\colon \Om\to [0,1]$ with $f_{x}(x)=1$ and $f_{x}(y)=0$ for all $y\in \Om\setminus O$.\ Since $C$ is compact, there exist $n\in \N$ and $x_1,\ldots, x_n\in C$ such that
 \[
 C\subseteq \bigcup_{m=1}^{n} \big\{f_{x_m}>\tfrac12\big\}.
 \]
 Defining $f:=\max_{m=1,\ldots, n} \min\{2f_{x_m},1\}$, the claim follows.
\end{proof}

\begin{lemma}\label{lem:abs-cont-radon}
Let $\nu_1\in \ca$ and $\nu_2\in \ca_r$ with $\nu_1\ll \nu_2$, i.e., $\nu_1(N)=0$ for all $N\in \BB$ with $|\nu_2|(N)=0$.\ Then, $\nu_1\in \ca_r$.
\end{lemma}

\begin{proof}
Since every Borel subset of a $|\nu_2|$-null set is again a $|\nu_2|$-null set, it follows that $|\nu_1|(N)=0$ for all $N\in \BB$ with $|\nu_2|(N)=0$, i.e., $|\nu_1|\ll |\nu_2|$.\ Let $B\in \BB$ and $\ep>0$.\ Since $|\nu_1|(\Om)<\infty$ with $|\nu_1|\ll |\nu_2|$, by \cite[Theorem 6.11]{Rudin1987}, there exists some $\de>0$ such that $|\nu_1|(A)<\ep$ for all $A\in \BB$ with $|\nu_2|(A)<\de$.\ Since $\nu_2$ is a Radon measure, there exists a compact set $C\subseteq B$ with $|\nu_2|(B\setminus C)<\de$, so that $|\nu_1|(B\setminus C)<\ep$.\ The proof is complete.
\end{proof}

The following result is crucial for all results in this paper, as it provides a continuous realisation of a uniform distribution on $[0,1]$.\ We refer to \cite[Proposition~9.1.12, p.~274]{Bogachev2007} for a proof.

\begin{lemma}\label{lem:uniform}
	Let $\rh\in \ca_{+,r}^1$ be atomless.\ Then, there exists a continuous function $V\colon\Om\to[0,1]$ that is uniform on $[0,1]$ under $\rh$.
\end{lemma}

We have the following result for the existence of simultaneous uniforms.

\begin{lemma}
	\label{lem:uniform-two-measures}
	Let $\rh_1,\rh_2\in\ca_{+,r}^1$ be atomless
	and $(A_n)_{n\in \N}\subset \BB$ with $\bigcup_{n\in \N}A_n=\Om$ and $A_m\cap A_n=\emptyset$ for all $m,n\in \N$ with $m\neq n$.\
	Then, there exists a Borel measurable function $W\colon\Om\to[0,1]$ such that
	\[
	\rh_i\bigl(A_n\cap\{W\le t\}\bigr)=t\,\rh_i(A_n)
	\quad\text{for all }t\in[0,1],\ n\in \N,\text{ and }i=1,2.
	\]
	In particular, $W$ is uniform on $[0,1]$ under both $\rh_1$ and $\rh_2$.
\end{lemma}

\begin{proof}
	Let $\rh:=\frac{\rh_1+\rh_2}2$ and $B\in \BB$ with $\rh(B)>0$.\ We first show that $B$ can be
	split into two Borel sets of equal mass under both measures $\rh_1$ and $\rh_2$.\ To that end, let $V_B\colon B\to[0,1]$ be uniform on $[0,1]$ under the atomless Radon probability measure
	$\rh(\,\cdot\,| B)$. For $s\in \big[0,\tfrac12\big]$, define
	\[
	B_s:=B\cap\{s\le V_B<s+1/2\}.
	\]
	Then, $\rh(B_s)=\frac{\rh(B)}2$ for every $s\in \big[0,\tfrac12\big]$. Moreover, the function
	$\big[0,\tfrac12\big]\to [0,1],\ s\mapsto\rh_1(B_s)$ is continuous, since
	\[
	|\rh_1(B_s)-\rh_1(B_t)|
	\le2\rh(B_s\mathbin{\triangle}B_t)=4|s-t|\,\rh(B).
	\]
	Since $\rh_1(B_0)+\rh_1\big(B_{\frac12}\big)=\rh_1(B)$, by the intermediate value
	theorem, there exists $s\in \big[0,\tfrac12\big]$ such that $\rh_1(B_s)=\frac{\rh_1(B)}2$.\ Then,
    \[
     \rh_2(B_s)=2\rh(B_s)-\rh_1(B_s)=\rh(B)-\frac{\rh_1(B)}2=\frac{\rh_2(B)}2.
    \]
	This allows to construct a sequence $(\xi_k)_{k\in \N}$ of random variables that are i.i.d.\ Bernoulli with probability $\tfrac12$ under $\rh_i(\, \cdot\, |B)$ for each $i\in \{1,2\}$ with $\rh_i(B)>0$, so that $W_B:=\sum_{k\in \N}2^{-k}\xi_k$ is uniform on $[0,1]$ under $\rh_i(\, \cdot\, |B)$ for each $i\in \{1,2\}$ with $\rh_i(B)>0$.\ Now, the claim follows by setting $W:=\sum_{n\in \N} W_{A_n}\one_{A_n}$ with $W_{A_n}:=0$ if $\rh(A_n)=0$ for $n\in \N$.
\end{proof}

The following lemma collects several facts on the support of signed (Radon) measures.

\begin{lemma}\label{lem:support}
Let $\nu\in \ca$.\ Then, $\supp \nu$ is closed.\ If $\nu\in \ca_{r}$, then $|\nu|(\Om\setminus\supp\nu)=0$, and
\[
 \esssup{\nu} f=\sup_{x\in\supp\nu}f(x)\quad \text{and}\quad \essinf{\nu} f=\inf_{x\in\supp\nu}f(x)\quad \text{for all }f\in \Cb.
\]
\end{lemma}

\begin{proof}
By definition of $\supp \nu$, for all  $x\in \Om\setminus\supp\nu$, there exists an open neighbourhood $O_x$ with $|\nu|(O_x)=0$, which implies that $O_x\subseteq \Om\setminus\supp\nu$ for all $x\in \Om\setminus\supp\nu$.\ We have therefore shown that $\Om\setminus \supp\nu$ is open, so that $\supp \nu$ is closed.\ 

Now, assume that $\nu\in \ca_r$.\ Then, for all $\ep>0$, there exists a compact $C\subseteq \Om\setminus\supp\nu$ such that 
\[
|\nu|(\Om\setminus\supp\nu)\leq |\nu|(C)+\ep.
\]
Since $C\subseteq \Om\setminus\supp\nu= \bigcup_{x\in \Om\setminus\supp\nu}O_x$ is compact, there exist $n\in \N$ and $x_1,\ldots, x_n\in \Om\setminus\supp\nu$ such that $C\subseteq \bigcup_{i=1}^nO_{x_i}$, which implies that
\[
|\nu|(\Om\setminus\supp\nu)\leq |\nu|(C)+\ep\leq \sum_{i=1}^n |\nu|(O_{x_i})+\ep=\ep.
\]
Letting $\ep\downarrow0$, it follows that $|\nu|(\Om\setminus\supp\nu)=0$.\

Let $f\in \Cb$, and define $M:=\sup_{x\in\supp\nu}f(x)$.\ Since $f(x)\le M$
for every $x\in\supp\nu$, we have
\[
 \{f>M\}\subseteq\Om\setminus\supp\nu,
\]
and therefore $|\nu|(f>M)=0$, which implies that $\esssup{\nu} f\leq M$.\ Conversely, for every $a<M$, there exists $x\in\supp\nu$ with
$f(x)>a$. By continuity of $f$, the set $\{f>a\}$ is an open neighbourhood of $x\in\supp\nu$.\ By definition of $\supp\nu$, it follows that $|\nu|(f>a)>0$.\ We have therefore proved that $\esssup{\nu} f=\sup_{x\in\supp\nu}f(x)$.\ Replacing $f$ with $-f$ yields $\essinf{\nu} f=\inf_{x\in\supp\nu}f(x)$.
\end{proof}

Finally, we collect some well-known properties of quantile functions.\ For the sake of a self-contained exposition, we again provide a short proof.

\begin{lemma}\label{lem:quantiles}\
\begin{enumerate}
\item[a)] Let $f\colon \Om\to \R$ be $\mu$-essentially bounded and Borel measurable.\ Then, the quantile function $q_f$ is nondecreasing on $[0,1]$, left-continuous on $(0,1]$, and right-continuous at $0$.\ Moreover, $q_f\in C([0,1])$ if and only if $\supp\big(\mu\circ f^{-1}\big)$ is connected. In this case,
\[
\supp \big(\mu\circ f^{-1}\big)=\big[q_f(0),q_f(1)\big].
\]
\item[b)] Let $q\in C([0,1])$ and $W\colon \Om\to [0,1]$ be Borel measurable and uniform on $[0,1]$ under $\mu$.\ Then, $q_{q(W)}\in C([0,1])$.\ If $q$ is nondecreasing, then $q_{q(W)}=q$.
\item[c)] For all $\mu$-essentially bounded Borel measurable functions $f_1,f_2\colon \Om\to \R$,
\begin{equation}\label{eq:quantile-contraction}
\int_0^1|q_{f_1}(u)-q_{f_2}(u)|\,\d u\leq \int_{\Om} |f_1-f_2|\, \d \mu.
\end{equation}
\end{enumerate}
\end{lemma}

\begin{proof}\
\begin{enumerate}
\item[a)] Let $\ga:=\mu\circ f^{-1}$, $F:=F_f$, $m:=q_f(0)$, and $M:=q_f(1)$.\ Then, $\supp \ga\subseteq [m,M]$ with $m,M\in \supp \ga$.\ If $m=M$, then $q_f(u)=m$ for all $u\in [0,1]$.\ We thus assume that $m<M$.\ Since $F$ is nondecreasing and right-continuous, $q_f$ is nondecreasing and left-continuous on $(0,1)$.\ Since $F(x)=0$ for all $x<m$ and $F(M)=1$, it follows that $m\leq q_f(u)\leq M$ for all $u\in (0,1)$.\ Moreover, for all $x\in (m,M)$, we have $0<F(x)<1$, $q_f(u)\leq x$ for all $u\in \big(0,F(x)\big]$, and $q_f(u)\geq x$ for all $u\in \big(F(x),1\big)$.\ This shows that $q_f$ is nondecreasing on $[0,1]$, right-continuous at $0$, and left-continuous at $1$.\ 

Now, assume that $q_f$ is discontinuous at some $u\in (0,1)$, i.e., $$x_1:=q_f(u)<\lim_{v\downarrow u}q_f(v)=:x_2.$$
Then, for all $x\in (x_1,x_2)$, we have $F(x)\geq F(x_1)\geq u$ and $F(x)<v$ for all $v\in (u,1)$, i.e., $F(x)=u$.\ Hence, $\ga\big((x_1,x_2)\big)=0$ with $m\leq x_1<x_2\leq M$, so that $\supp \ga$ is not connected.\ Conversely, assume that $\supp \ga$ is not connected.\ Since $\supp \ga$ is closed with $m,M\in \supp \ga$, there exist $x_1,x_2\in (m,M)$ with $x_1<x_2$ and $\ga\big((x_1,x_2)\big)=0$.\ Then, $u:=F(x_1)\in (0,1)$ and $F(x)=u$ for all $x\in [x_1,x_2)$, so that $q_f(u)\leq x_1$ and $q_f(v)\geq x_2$ for all $v\in (u,1)$.\ Hence, $q_f$ is discontinuous at $u$. Last but not least, if $\supp\ga$ is connected, it follows that $\supp\ga=[m,M]$ since $\supp\ga\subseteq [m,M]$ with $m,M\in \supp\ga$.

\item[b)] Since $f:=q(W)$ only takes values in the compact interval $q([0,1])$ and, for every nonempty relatively open subset $O\subseteq q([0,1])$, the set $q^{-1}(O)$ is a nonempty relatively open subset of $[0,1]$, it follows that $\mu\big(f\in O\big)=\la\big(q^{-1}(O)\big)>0$, where $\la$ denotes the Lebesgue measure on $[0,1]$.\ Hence, $\supp \big(\mu\circ f^{-1}\big)=q([0,1])$, and part a) yields that $q_f\in C([0,1])$.

Now, let $q$ be nondecreasing, and $u\in (0,1)$.\ Since $q$ is nondecreasing and continuous, for all $x\in \R$, we have $$F_f(x)=\la\big(\{v\in [0,1]\colon q(v)\leq x\}\big)\geq u\quad \text{if and only if}\quad q(u)\leq x.$$ Hence, $q_f(u)=q(u)$ for all $u\in (0,1)$ and, by right-continuity at $0$ and left-continuity at $1$, it follows that $q_f=q$.

\item[c)] For all $u\in (0,1)$, $x\in \R$, and $i=1,2$, we have $q_{f_i}(u)\leq x$ if and only if $u\leq F_{f_i}(x)$.\ Hence, by Fubini's theorem,
\begin{align*}
\int_0^1|q_{f_1}(u)-q_{f_2}(u)|\,\d u&=\int_0^1\int_\R\big|\one_{\{q_{f_1}(u)\leq x\}}-\one_{\{q_{f_2}(u)\leq x\}}\big|\,\d x\,\d u\\
&=\int_\R|F_{f_1}(x)-F_{f_2}(x)|\,\d x.
\end{align*}
Since $|F_{f_1}(x)-F_{f_2}(x)|\leq \mu(f_1\leq x<f_2)+\mu(f_2\leq x<f_1)$ for all $x\in \R$,  using again Fubini's theorem, we obtain
\begin{align*}
\int_\R|F_{f_1}(x)-F_{f_2}(x)|\,\d x&\leq \int_\Om\int_\R\one_{[f_1,f_2)}(x)\one_{\{f_1<f_2\}}+\one_{[f_2,f_1)}(x)\one_{\{f_1>f_2\}}\,\d x\,\d \mu\\
&=\int_\Om |f_1-f_2|\, \d \mu.
\end{align*}
\end{enumerate}
\end{proof}

\section{Approximation results}\label{sec:approximation}

In this section, we provide approximations that form the basis for the results in Sections \ref{sec:automatic-fatou-extension}--\ref{sec:elicitation}.

\begin{lemma}\label{lem:periodic-quantile-average}
Let $U\colon \Cb\to \R$ be $\mu$-law-invariant, quasiconvex, and norm lower semicontinuous, $V\colon \Om\to [0,1]$ be continuous and uniform on $[0,1]$ under $\mu$, and $g\in\Cb$ with $q_g\in C([0,1])$. For $\de\in(0,1)$, set
\begin{equation}\label{eq.def.Adelta}
 A_\de g:=\frac1\de\int_0^\de q_g\big(\ta(V+s)\big)\,\d s\quad\text{with}\quad \ta(t)=2\dist(t,\Z)\quad \text{for }t\in \R.
\end{equation}
Then, $A_\de g\in \Cb$ for all $\de\in(0,1)$, and
\begin{equation}\label{eq:periodic-quantile-average}
U(g)=\sup_{\de\in (0,1)}U(A_\de g).
\end{equation}
Moreover, for all $g_1,g_2\in \Cb$ with $q_{g_i}\in C([0,1])$ for $i=1,2$ and $\de\in (0,1)$,
\begin{equation}\label{eq:periodic-quantile-average.2}
\|A_\de g_1-A_\de g_2\|_\infty\leq \frac1\de\int_0^1|q_{g_1}(u)-q_{g_2}(u)|\,\d u.
\end{equation}
\end{lemma}

\begin{proof}
First, observe that $V+s$ is uniform on $[s,s+1]$ and therefore $\ta(V+s)$ is again uniform on $[0,1]$ for each $s\in \R$, see also \cite[Section~4.2]{LEcuyerMungerTuffin2010}. As a consequence, $q_g\big(\ta(V+s)\big)$ has the same law as $g$ for all $s\in \R$.\ Now, let $\de\in (0,1)$. Since $q_g\colon [0,1]\to \R$ is bounded and uniformly continuous, it follows that 
\[
\frac1m\sum_{k=0}^{m-1}
q_g\Big(\ta\big(V+\tfrac{k\delta}{m}\big)\Big)\in \Cb\quad\text{for all }m\in \N
\]
and
\[
\lim_{m\to \infty}\bigg\|A_\de g-\frac1m\sum_{k=0}^{m-1}
q_g\Big(\ta\big(V+\tfrac{k\delta}{m}\big)\Big)\bigg\|_\infty=0.
\]
Using norm lower semicontinuity, quasiconvexity, and law-invariance of $U$ together with the fact that $q_g\big(\ta(V+s)\big)$ has the same law as $g$ for all $s\in \R$,
\begin{align*}
U(A_\de g)&\leq \liminf_{m\to \infty} U\bigg(
\frac1m\sum_{k=0}^{m-1}q_g\Big(
\ta\big(V+\tfrac{k\delta}{m}\big)\Big)\bigg)\leq \liminf_{m\to \infty}\max_{k=0,\ldots, m-1}U\bigg(q_g\Big(
\ta\big(V+\tfrac{k\delta}{m}\big)\Big)\bigg)\\
&\le U(g).
\end{align*}
Using again the uniform continuity of $q_g$ together with the fact that $\tau$ is $2$-Lipschitz,
\[
\lim_{\de\downarrow 0}\big\|A_\de g-q_g\big(\ta(V)\big)\big\|_\infty=0.
\]
Since $\tau(V)$ is uniform on $[0,1]$ under $\mu$, the norm lower semicontinuity and $\mu$-law-invariance of $U$ thus yield
\[
U(g)=U\Big(q_g\big(\ta(V)\big)\Big)\leq \liminf_{\de\downarrow 0} U(A_\de g),
\]
which proves \eqref{eq:periodic-quantile-average}.

It remains to prove \eqref{eq:periodic-quantile-average.2}.\ To that end, let $g_1,g_2\in \Cb$ with $q_{g_i}\in C([0,1])$ for $i=1,2$, $\de\in (0,1)$, and $\ps:=|q_{g_1}-q_{g_2}|$.\ Then, by definition of $\ta$, it follows that
\[
\int_0^{1}\ps\big(\ta(v+s)\big)\,\d s=\int_0^1\ps\big(\ta(s)\big)\,\d s=2\int_0^{\frac12}\ps(2s)\, \d s=\int_0^1\ps(u)\,\d u\quad \text{for all }v\in [0,1].
\]
Hence,
\[
|A_\de g_1-A_\de g_2|\leq \frac1\de\int_0^\de\ps\big(\ta(V+s)\big)\,\d s\leq \frac1\de\int_0^1\ps\big(\ta(V+s)\big)\,\d s= \frac1\de\int_0^1\ps(u)\,\d u.
\]
The proof is complete.
\end{proof}

\begin{lemma}\label{lem:interval-minorants}
Let $f\in \Cb$ and $\ep>0$.\ Then, there exist $n\in \N$ and functions $g_1,\ldots,g_n\in\Cb$ such that
\begin{equation}\label{eq:interval-minorants.1}
 \inf_{x\in \Om} f(x)\leq g_i\le f\quad \text{and}\quad q_{g_i}\in C([0,1])\quad \text{for }i=1,\ldots, n,
\end{equation}
as well as
\begin{equation}\label{eq:interval-minorants.2}
  f-\ep\le_\mu\frac1n\sum_{i=1}^n g_i\quad\text{and}\quad \min_{i=1,\ldots, n}p_\mu (f-g_i)\le\ep.
\end{equation}
\end{lemma}

\begin{proof}
W.l.o.g.\ we may assume that $ \inf_{x\in \Om} f(x)=0$, so that $f\geq 0$.\ Let $b:=\esssup{\mu} f$.\ If $b=0$, one may simply set $n:=1$ and $g_1:=f$ and the claim follows.\ Therefore, assume that $b>0$, and choose $t\in (0,b)$ and $n\in\N$ with
$b-t+\tfrac{t}n<\ep$.\ Since $t<b$, the set $A=\{f>t\}$ has positive measure.\ By Lemma~\ref{lem:uniform}, there exists $V\colon\Om\to[0,1]$ continuous and uniform on $[0,1]$ under $\mu(\,\cdot\,| A)$.\ Let $\ph_1,\ldots, \ph_n\colon [0,1]\to[0,1]$ be continuous and surjective with
\[
\sum_{i=1}^n\big(1-\varphi_i(v)\big)\leq 1\quad \text{for all }v\in [0,1],
\]
and define
\[
g_i:=f\wedge\big(t\ph_i(V)\big)\quad \text{for }i=1,\ldots, n.
\]
Since $\varphi_i\colon [0,1]\to[0,1]$ is continuous and surjective, and $V$ is uniform on $[0,1]$, conditionally on $A$, where $g_i=t\ph_i(V)$, we find that $\supp \big(\mu\circ g_i^{-1}\big)=[0,t]$, so that, by Lemma \ref{lem:quantiles} a), the quantile of $g_i$ is continuous for $i=1,\ldots, n$. By construction, $g_i\leq f$ for $i=1,\ldots, n$.\ Moreover,
\begin{align*}
0&\leq f-\frac1n\sum_{i=1}^n g_i=f-(f\wedge t)+(f\wedge t)-\frac1n\sum_{i=1}^n g_i\\
&\leq (f-t)_++\frac{t}n\sum_{i=1}^n\big(1-\ph_i(V)\big)\leq_\mu b-t+\frac{t}n\leq \ep.
\end{align*}
Since $f-g_i\ge0$ for $i=1,\ldots, n$, we find that
\[
\frac1n\sum_{i=1}^n p_\mu(f-g_i)=\int_\Om f-\frac1n \sum_{i=1}^n g_i\, \d \mu\leq \ep.
\]
The proof is complete.
\end{proof}

\begin{lemma}\label{lem:approximation-regular.finite}
 Let $n\in \N_0$, $\rh_1,\ldots, \rh_n\in \ca_{+,r}^1$ be atomless, $\nu\in \ca_{+,r}$, and $f\colon \Om\to [0,1]$ be Borel measurable.\ Then, there exists a sequence $(g_k)_{k\in \N}$ of continuous functions $\Om\to [0,1]$ with $\int_\Om |f-g_k|\, \d \nu \to 0$ as $k\to \infty$ and
 \begin{align*}
 &\supp\big(\rh_i\circ g_k^{-1}\big)=[0,1]\quad \text{for all }k\in \N\text{ and } i=1,\ldots, n.
 \end{align*} 
\end{lemma}

\begin{proof}
 We first show that, for all $k\in \N$, there exists a continuous function $f_k\colon \Om\to [0,1]$ with
 \begin{equation}\label{eq:lusin}
 \int_\Om |f-f_k|\,\d \nu\leq \frac{1+\nu(\Om)}k.
 \end{equation}
 To that end, let $k\in \N$ and $B_m:=\big\{f\geq \tfrac mk\big\}$ for $m=1,\ldots, k$.\ Since $\nu$ is a Radon measure, for $m=1,\ldots, k$, there exist compact sets $K_m\subseteq B_m$ and $L_m\subseteq \Om\setminus B_m$ with $\nu\big(\Om\setminus (K_m\cup L_m)\big)\leq \frac1k$ and, by Lemma \ref{lem:compact-open}, applied to the compact set $K_m$ and the open set $\Om\setminus L_m$, a continuous function $\ps_m\colon \Om\to [0,1]$ with $\ps_m(x)=1$ for all $x\in K_m$ and $\ps_m(y)=0$ for all $y\in L_m$, so that
 \[
 \int_\Om |\one_{B_m}-\ps_m|\,\d \nu\leq \nu\big(\Om\setminus (K_m\cup L_m)\big)\leq \frac1k.
 \]
 Since $0\leq f-\frac1k\sum_{m=1}^k\one_{B_m}\leq \frac1k$, the function $f_k:=\frac1k\sum_{m=1}^k\ps_m$ satisfies \eqref{eq:lusin}.

 If $n=0$, the claim follows with $g_k:=f_k$ for all $k\in \N$.\ Now, assume that $n\in \N$.\ Since $\rh_1,\ldots, \rh_n$ are atomless with $\rh_i(\supp \rh_i)=1$ for $i=1,\ldots, n$, see Lemma \ref{lem:support}, and the set of all $x\in \Om$ with $\nu(\{x\})>0$ is countable, there exist $x_i\in\supp\rh_i$ with $\nu(\{x_i\})=0$ for $i=1,\ldots, n$ and $x_i\neq x_j$ for $i,j=1,\ldots, n$ with $i\neq j$.\ Using the fact that $\Om$ is a Hausdorff space and $\nu$ is a Radon measure with $\nu(\Om)<\infty$ and $\nu(\{x_i\})=0$ for $i=1,\ldots, n$, for all $k\in \N$, there exist pairwise disjoint open sets $O_{k,1},\ldots, O_{k,n}$ with $x_i\in O_{k,i}$ for $i=1,\ldots, n$ and
    \[
    \nu\bigg(\bigcup_{i=1}^nO_{k,i}\bigg)\leq \frac1k.
    \]
    Let $i\in \{1,\ldots, n\}$ and $k\in \N$.\ Since $x_i\in \supp\rh_i$, it follows that $\rh_i(O_{k,i})>0$.\ Therefore, since $\rh_i$ is a Radon measure, there exists a compact
	$C_{k,i}\subseteq O_{k,i}$ with $\rh_i(C_{k,i})>0$ and, by Lemma \ref{lem:compact-open}, a
	continuous function $\ph_{k,i}\colon \Om\to [0,1]$ with $\ph_{k,i}(x)=1$ for all 
	$x\in C_{k,i}$ and $\ph_{k,i}(y)=0$ for all  $y\in \Om\setminus O_{k,i}$.\ By Lemma~\ref{lem:uniform}, there is a continuous function $f_{k,i}\colon \Om\to [0,1]$ that is uniform under $\rh_i(\,\cdot\, | C_{k,i})$.\ Set
	\[
	g_k:=\sum_{i=1}^n\ph_{k,i}f_{k,i}+\bigg(1-\sum_{i=1}^n\ph_{k,i}\bigg)f_k.
	\]
	Since $O_{k,1},\ldots,O_{k,n}$ are pairwise disjoint, $g_k$ takes values in $[0,1]$.\
	On $C_{k,i}$, $g_k$ equals $f_{k,i}$, so that $\supp\big(\rh_i\circ g_k^{-1}\big)=[0,1]$ for $i=1,\ldots, n$ and
	$$
    \int_\Om|g_k-f_k|\, \d \nu\le \frac1k.
	$$
    Together with \eqref{eq:lusin}, it follows that $\int_\Om |f-g_k|\, \d \nu\to 0$ as $k\to \infty$.
\end{proof}

The following lemma refines Lemma \ref{lem:uniform} by showing that every random variable that is uniform on $[0,1]$ under $\mu$ can be approximated by a sequence of continuous functions that are uniform on $[0,1]$ under $\mu$.

\begin{lemma}\label{lem:approx-uniform}
Let $\si\in \ca_{+,r}$ and $W\colon\Om\to[0,1]$ be Borel measurable and uniform on $[0,1]$ under $\mu$.\ Then, there exists a sequence $(V_k)_{k\in \N}$ of continuous functions $\Om\to [0,1]$ that are uniform on $[0,1]$ under $\mu$ with
\[
\lim_{k\to \infty}\int_\Om |W-V_k|\,\d (\mu+\si)=0.
\]
\end{lemma}

\begin{proof}
Let $\nu:=\mu+\si\in \ca_{+,r}$, $V\colon \Om\to [0,1]$ be continuous and uniform on $[0,1]$ under $\mu$, see Lemma \ref{lem:uniform}, and $k\in \N$.\ Then, by Lemma \ref{lem:approximation-regular.finite}, there exists a continuous function $f_k\colon \Om\to [0,1]$ with
\begin{equation}\label{eq:approx-uniform.1}
\int_\Om |W-f_k|\,\d \nu\leq \frac1k.
\end{equation}
We show that there exists $s_k\in \big(0,\frac1k\big)$ such that
\begin{equation}\label{eq:approx-uniform.2}
\mu\big(f_k+s_kV=x\big)=0\quad \text{for all }x\in \R.
\end{equation}
To that end, let $\pi:=\mu\circ (f_k,V)^{-1}$ and $\ell_{s,x}:=\big\{(z,v)\in \R\times[0,1]\colon z+sv=x\big\}$ for $s>0$ and $x\in \R$, so that $\mu(f_k+sV=x)=\pi(\ell_{s,x})$.\ Since $V$ is uniform on $[0,1]$ under $\mu$, we have $\pi(\{(z,v)\})\leq \mu(V=v)=0$ for all $(z,v)\in \R\times[0,1]$.\ For $(s,x),(t,y)\in (0,\infty)\times \R$ with $(s,x)\neq (t,y)$, it follows that $\ell_{s,x}$ and $\ell_{t,y}$ intersect in at most one point $(z,v)\in \R\times[0,1]$, so that $$\pi(\ell_{s,x}\cap \ell_{t,y})=\pi(\{(z,v)\})=0.$$
 Hence, if $m,n\in \N$ and $(s_1,x_1),\ldots, (s_n,x_n)\in (0,\infty)\times \R$ are pairwise distinct with $\pi(\ell_{s_i,x_i})>\frac1m$ for $i=1,\ldots, n$, then
\[
1\geq \pi\bigg(\bigcup_{i=1}^n\ell_{s_i,x_i}\bigg)=\sum_{i=1}^n\pi(\ell_{s_i,x_i})>\frac nm,
\]
i.e., $n<m$.\ Consequently, the set of all $(s,x)\in (0,\infty)\times \R$ with $\pi(\ell_{s,x})>0$ is countable, so that there exists some $s_k\in \big(0,\frac1k\big)$ with $\pi(\ell_{s_k,x})=0$ for all $x\in \R$, i.e., \eqref{eq:approx-uniform.2} holds.

Now, let $g_k:=f_k+s_kV$.\ By \eqref{eq:approx-uniform.2}, the distribution function $F_{g_k}$ of $g_k$ under $\mu$ is continuous, so that $V_k:=F_{g_k}(g_k)$ is a continuous function $\Om\to [0,1]$ that is uniform on $[0,1]$ under $\mu$, see \cite[Lemma D.10]{zbMATH08144690}.\ Since $0\leq s_kV\leq \frac1k$, \eqref{eq:approx-uniform.1} implies that
\begin{equation}\label{eq:approx-uniform.3}
\int_\Om |W-g_k|\,\d \nu\leq \frac{1+\nu(\Om)}{k}.
\end{equation}
 Let $\ep>0$ and $x\in \R$.\ Then,
 \[
  F_{g_k}(x)\leq \mu(W\leq x+\ep)+\mu\big(|W-g_k|>\ep\big)\leq F_W(x)+\ep+\mu\big(|W-g_k|>\ep\big)
 \]
 and, analogously,
  \[
  F_{g_k}(x)\geq \mu(W\leq x-\ep)-\mu\big(|W-g_k|>\ep\big)\geq F_W(x)-\ep-\mu\big(|W-g_k|>\ep\big),
 \]
 so that
 \[
 |F_W(x)-F_{g_k}(x)|\leq \ep+\mu\big(|W-g_k|>\ep\big).
 \]
 Hence, by Markov's inequality and \eqref{eq:approx-uniform.3},
\begin{align*}
|F_W(x)-F_{g_k}(x)|\leq \ep+\frac1\ep\int_\Om|W-g_k|\,\d \mu\leq \ep+\frac{1+\nu(\Om)}{k\ep}\leq \big(2+\nu(\Om)\big)\ep
\end{align*}
for all $k\in \N$ with $k\geq \frac1{\ep^2}$.\ We thus obtain
\begin{align*}
|W-V_k|&=|F_W(W)-F_{g_k}(g_k)|\leq \big|F_W(W)-F_W(g_k)\big|+\big|F_W(g_k)-F_{g_k}(g_k)\big|\\
&\leq |W-g_k|+\big(2+\nu(\Om)\big)\ep
\end{align*}
for all $k\in \N$ with $k\geq \frac1{\ep^2}$.\ Now, the claim follows from \eqref{eq:approx-uniform.3}.
\end{proof}

The following corollary shows that every bounded Borel measurable function can be approximated in $L^1(\mu)$ by continuous functions with prescribed continuous quantile functions.\ It is used in the proofs of Theorem \ref{thm:extension}, Theorem \ref{thm:elicitation}, and Theorem \ref{thm:monotone-elicitation}.

\begin{corollary}\label{lem:prescribed-quantiles}
Let $f\colon \Om\to \R$ be bounded and Borel measurable, $\si\in \ca_{+,r}$ be singular to $\mu$, and $(q_k)_{k\in \N}\subset C([0,1])$ be a uniformly bounded sequence of nondecreasing functions with $q_k\to q_f$ in $L^1([0,1])$ as $k\to \infty$.\ Then, there exists a norm-bounded sequence $(f_k)_{k\in \N}\subset \Cb$ with $q_{f_k}=q_k$ for all $k\in \N$,
\[
\lim_{k\to \infty}\int_\Om|f-f_k|\,\d\mu=0,\quad \text{and}\quad \lim_{k\to \infty}\int_\Om \big|f_k-q_k(1)\big|\,\d \si=0.
\]
\end{corollary}

\begin{proof}
Since $\mu$ is atomless, by \cite[Lemma D.17]{zbMATH08144690}, there exists a Borel measurable function $W\colon\Om\to[0,1]$ that is uniform on $[0,1]$ under $\mu$ with $f=q_{f}(W)$ $\mu$-a.e.\ Since $\si$ is singular to $\mu$, there exists a set $N\in \BB$ with $\mu(N)=0$ and $\si(\Om\setminus N)=0$ and, replacing $W$ by $W\one_{\Om\setminus N}+\one_N$, we may w.l.o.g.\ assume that $W=1$ $\si$-a.e.\ By Lemma \ref{lem:approx-uniform}, there exists a sequence $(V_j)_{j\in \N}$ of continuous functions $\Om\to [0,1]$ that are uniform on $[0,1]$ under $\mu$ with $V_j\to W$ in $L^1(\mu+\si)$ as $j\to \infty$.\ Let $k\in \N$.\ Since $q_k$ is bounded and uniformly continuous, $q_k(V_j)\to q_k(W)$ in $L^1(\mu+\si)$ as $j\to \infty$, so that there exists some $j_k\in \N$ with
\[
\int_\Om \big|q_k(V_{j_k})-q_k(W)\big|\,\d (\mu+\si)\leq \frac1k.
\]
We define $f_k:=q_k(V_{j_k})$.\ Then, $f_k\in \Cb$ with $\|f_k\|_\infty\leq \sup_{u\in [0,1]}|q_k(u)|$ and, by Lemma \ref{lem:quantiles} b), $q_{f_k}=q_k$.\ Since $W$ is uniform on $[0,1]$ under $\mu$ with $f=q_f(W)$ $\mu$-a.s.,
\begin{align*}
\int_\Om|f-f_k|\,\d \mu&\leq \frac1k+\int_\Om \big|q_k(W)-q_f(W)\big|\,\d \mu\\
&=\frac1k+\int_0^1|q_k(u)-q_f(u)|\,\d u\to 0\quad \text{as }k\to \infty.
\end{align*}
Moreover, since $W=1$ $\si$-a.e.,
\[
\int_\Om \big|f_k-q_k(1)\big|\,\d \si=\int_\Om \big|q_k(V_{j_k})-q_k(W)\big|\,\d \si\leq \frac1k\quad \text{for all }k\in \N.
\]
The proof is complete.
\end{proof}


\end{document}